\documentclass[aps,
pra, 
twocolumn, 
superscriptaddress,
10pt,
]{revtex4-2}

\usepackage{graphicx}
\usepackage{dcolumn}
\usepackage{bm}
\usepackage{xcolor}
\usepackage{amsmath} 
\usepackage{amssymb}

\newcommand{\edd}{\varepsilon_{\mathrm{dd}}}
\newcommand{\dd}{\mathrm{d}}
\newcommand{\rr}{\mathbf r}
\newcommand{\rrp}{\mathbf r'}

\begin{document}


\title{Hollowing transition in shell-trapped dipolar Bose–Einstein condensates}

\author{P. C. Diniz}
\affiliation{São Carlos Institute of Physics, University of São Paulo,
IFSC - USP, 13566-590, São Carlos, SP, Brazil}

\author{A. R. P. Lima}
\email{aristeu@unilab.edu.br}
\affiliation{Instituto de Ciências Exatas e da Natureza\\
Universidade da Integração Internacional da Lusofonia
Afro-Brasileira, Campus das Auroras, Acarape-Ceará, Brazil.}

\author{E. A. L. Henn}
\email{ehenn@ifsc.usp.br}
\affiliation{São Carlos Institute of Physics, University of São Paulo,
IFSC - USP, 13566-590, São Carlos, SP, Brazil}
\affiliation{Center for Quantum Science and Technology, University of São Paulo}

\date{\today}

\begin{abstract}
We investigate the ground state of a dipolar Bose--Einstein condensate in a spherically symmetric shell-shaped trap within the Thomas--Fermi regime. Using numerical solutions of the dipolar Thomas--Fermi equation and a perturbative expansion in the dipolar interaction strength, we characterize how dipolar interactions modify the density profile and the transition from a filled cloud to a hollow shell. The numerical results show that dipolar interactions favor an earlier onset of the hollowing transition and produce distinct deformations of the inner and outer boundaries. For the quartic trap considered here, the outer surface elongates along the polarization direction, while the inner surface evolves toward an oblate shape. The perturbative treatment reveals a fundamental difference in the dipolar response of the two surfaces. The outer boundary develops a quadrupolar deformation at first order, whereas the inner boundary remains unaffected at first order, responds isotropically at second order, and develops its first anisotropic deformation only at third order. This hierarchy arises from multipolar cancelations of the dipolar field inside the density void and holds for arbitrary radial trapping potentials supporting an initially hollow condensate. We further show that the leading shift of the hollowing transition is quadratic in the dipolar interaction strength. The formation of a density void also introduces irregular multipoles, beginning with a quadrupolar contribution. These results connect the topology of the Thomas--Fermi volume to the geometry of its boundaries and the multipolar structure of the dipolar response.
\end{abstract}

\maketitle

\section{Introduction}

Bosonic quantum gases are well established as a versatile platform to investigate a myriad of phenomena, from textbook physics to the quantum simulation of systems that are anything but akin to a quantum fluid, such as solid-state physics \cite{Bloch2008, ISI:000440416700001}. Such versatility comes from the wide-range tunability of both trapping potential and interaction. The trapping potential can be used to adjust dimensionality, from 1D to 3D \cite{PhysRevA.66.013615, PhysRevLett.85.3745, PhysRevLett.84.2551}, to create periodic potentials \cite{PhysRevLett.88.170406,Gross995}, as in solids, to make box-like traps \cite{ISI:000228752700007}, as in textbooks, or to engineer non-trivial trapping environments such as shells with adjustable thickness \cite{garraway_2016_dsar9-b4f29, PhysRevA.69.023605}.

This last configuration, of quantum fluids trapped in shell-shaped potentials, has been proposed theoretically to be realized via RF-dressed potentials \cite{PhysRevLett.86.1195} and theoretically studied in several seminal works \cite{Guo_2022,10.1063/5.0123440,10.1116/5.0242948,TONONI20241}. On Earth, gravitational sag strongly distorts the shell configuration, localizing the condensate near the bottom of the bubble-like volume available to the atoms rather than allowing it to fill the shell and, thereby, yield an effective 2D trapping \cite{Merloti_2013, PhysRevLett.133.143401, Arazo_2021}. 

In recent years, there has been renewed interest in this configuration, motivated by the realization of bubble traps in microgravity environments onboard the International Space Station \cite{2022Natur.606..281C,lundblad2019shell}. In this context, several previous studies have addressed the characterization of BEC condensation and its excitations \cite{PhysRevA.75.013611,PhysRevA.98.013609,Padavic_2017}, the study of vortices \cite{PhysRevA.103.053306} and anti-vortices \cite{PhysRevA.102.043305}, the topological superfluid phase transition \cite{PhysRevResearch.4.013122} and the BEC-BCS crossover \cite{PhysRevA.105.033324}, among others.

In turn, the wide-range control of interactions has also allowed the investigation of many phenomena, including an alternative approach to realize a bubble shaped quantum gas. In the context of mixtures of Bose-Einstein condensates of different atomic species, the ability to tune the intra- and interspecies interaction strengths allows one to probe different miscibility regimes \cite{PhysRevA.103.063301,Kumar_2017,Papp2008}. In the immiscible regime, where repulsive interspecies interactions are dominant, the two species spatially separate and, in the case of spherical trapping, the outer species effectively forms a bubble-shaped Bose-Einstein condensate. This regime has been recently studied theoretically and realized experimentally \cite{PhysRevA.106.013309}.

The problem of a bosonic quantum gas becomes considerably more challenging and interesting when dipole-dipole interactions (DDI) are considered. The spherical geometry is combined with an interaction term that is anisotropic and long-range, in contrast to the usual short-range and isotropic $s$-wave interaction. As a result, the spherical geometry, which is isotropic by itself, acquires a preferred direction set by the polarization axis. This scenario has been investigated in the context of thin shells, both numerically \cite{PhysRevA.85.053631} and through a variational approach \cite{Diniz:2020aa}. For sufficiently strong dipolar interactions, the thin-shell dipolar gas spontaneously contracts towards the equator, effectively forming a thick ring. The spatial extent of this ring is limited by the interplay between dipolar interactions, which are attractive in the polar direction and repulsive along the azimuthal direction, and $s$-wave interactions. The addition of beyond-mean-field energy corrections \cite{PhysRevA.84.041604,PhysRevA.86.063609} allows one to predict that these rings may break into ring solids or supersolids \cite{ringsolids, PhysRevLett.132.026001}. This scenario only becomes richer with the recent progress on polar molecules, which have been Bose-condensed \cite{Bigagli2024} and in which self-bound droplets have been observed \cite{Zhang2026}.

While the interatomic s-wave interaction can be made negligible \cite{PhysRevLett.99.010403}, the most common scenario is the interaction-dominated regime, where the kinetic energy can be fully neglected and the Thomas-Fermi approximation allows one to describe the static and dynamic properties of a BEC \cite{Bloch2008, Eberlein2005}. In this work, we investigate a dipolar bosonic quantum gas in the Thomas-Fermi regime trapped in a thick shell with variable thickness and across the hollowing transition. 

In this scenario, the density distribution depends both on the trapping parameters, developing a central cavity as the trap evolves from a quartic confinement towards a thick shell, and on the dipolar strength, which modifies the density distribution in the polar direction. Of particular interest is how dipolar interactions affect the onset of cavity formation and whether the inner and outer surfaces of the resulting shell respond in the same way to the anisotropy of the interaction. Towards this goal, we first obtain numerical solutions of the dipolar Thomas-Fermi equation through energy minimization. Then, we proceed with a perturbative approach to treat the effect of the dipole-dipole interaction on the Thomas-Fermi density distribution. The choice of a perturbative approach allows us to identify physically relevant terms governing the evolution of the external and internal borders of the shell-shaped condensate, as well as to provide (se\-mi\-)-analytical expressions for the ground-state density distribution that are useful, for example, in calculations of oscillation modes.

This work is organized starting with the theory section, where we present the main aspects of our approach: the shell-shaped trapping potential, the energy minimization numerical procedure and the perturbative approach within the Thomas-Fermi description. We defer the details of the calculations to the Appendixes. We then show our results for the density distribution of the dBEC in the shell and discuss its general characteristics. We finish by discussing possible extensions of our work.

\section{Theory and Methods}
\subsection{Dipolar BEC and the Thomas-Fermi approximation in a shell-shaped trap}

The typical description of a dipolar BEC is performed through the time-independent Gross-Pitaevskii equation with the dipole-dipole interaction potential $\Phi_{dd}$ 
\begin{equation}\label{GPE}
\mu\Psi(\mathbf r)=\left[-\frac{\hbar^2\nabla^2}{2m}+V_{sh}\left({\mathbf r}\right)
+g|{\Psi(\mathbf r)}|^2+\Phi_{dd}\right]\Psi(\mathbf r),\
\end{equation}
where $\mu$ is the chemical potential, $g=\frac{4\pi\hbar^2}{m}a_s$ is the short-range interaction coupling constant, with $a_s$ being the $s$-wave scattering length, and $V_{sh}$ is the external trapping potential, later taken to be spherically symmetric and shell-shaped. The dipolar potential is given by
\begin{equation}
\Phi_{\mathrm{dd}}(\rr)
=\int \dd^3r'\,V_{\mathrm{dd}}(\rr-\rrp)n(\rrp)    
\label{eq:fidd}
\end{equation}
 with 
 \begin{equation}
     V_{\mathrm{dd}}(\rr)=\frac{C_{\mathrm{dd}}}{4\pi}\frac{1-3\cos^2\theta}{r^3}
     \label{eq:vdd}
 \end{equation} 
 the dipole-dipole interaction for polarized dipoles along the $\hat{z}$ direction, $n(\rr)=|{\Psi(\vec{r})}|^2$ the atomic density and $C_{dd}$ the dipolar coupling constant that depends on the nature, either magnetic or electric of the dipoles. We also define the usual dimensionless dipolar strength parameter according to $\edd\equiv\frac{C_{\mathrm{dd}}}{3g}$.

In the Thomas-Fermi approximation we neglect the kinetic energy and the stationary density satisfies
\begin{equation}
\mu=V_{sh}(\rr)+g n(\rr)+\Phi_{\mathrm{dd}}[n](\rr),
\label{eq:TF}
\end{equation}
where we have explicitly written the density dependence of the dipolar potential as $\Phi_{dd}[n]$.

The shell geometry can be realized with radio-frequency dressed magnetic
potentials, in which atoms follow an adiabatic dressed-state energy surface
whose minimum lies on a closed shell \cite{PhysRevLett.86.1195}. For a
spherically symmetric magnetic confinement, the corresponding radial
adiabatic potential has the generic form

\begin{equation}
V_{\rm rf}(r)
=
\sqrt{
\Delta^2(r)
+
\Omega_{\rm rf}^2
},
\label{eq:rf_dressed_general}
\end{equation}
where $\Delta(r)$ is the local detuning and $\Omega_{\rm rf}$ is the
radio-frequency coupling. 
For a harmonic magnetic trap, the detuning can be written as
\begin{equation}
\Delta(r)=\alpha(r^2-r_0^2).
\label{eq:rf_detuning_radial}
\end{equation}
Expanding Eq.~(\ref{eq:rf_dressed_general}) to leading order
in the near-resonant regime, $|\Delta(r)|\ll\Omega_{\rm rf}$,
motivates the quartic model, valid near the potential minimum:
\begin{equation}
V_{sh}(r)=A(r^2-\gamma)^2,
\qquad r^2=\rho^2+z^2.
\label{eq:mexican_hat}
\end{equation}
Here, $A=\alpha^2/(2\Omega_{\rm rf})$ and
$\gamma=r_0^2$, with $\Delta$ and $\Omega_{\rm rf}$
expressed in energy units. For $\gamma=0$ the trap has a single minimum
at the origin, whereas increasing $\gamma$ shifts the minimum of the trap to
$r=\sqrt{\gamma}$ and continuously favors a shell-shaped Thomas-Fermi
volume.


In the absence of dipolar interactions, the Thomas--Fermi density is
\begin{equation}
n_0(r)
=
\frac{1}{g}
\left[
\mu_0-A(r^2-\gamma)^2
\right]_+ ,
\label{eq:mexican_hat_n0}
\end{equation}
with the short-hand
\begin{equation}
\qquad
[\bullet]_+\equiv \bullet\,\Theta(\bullet).
\end{equation}
Here, $\Theta$ denotes the Heaviside function.

The Thomas--Fermi boundaries then follow directly from
$V_{sh}(r)=\mu_0$,
\begin{equation}
r^2=\gamma\pm\sqrt{\frac{\mu_0}{A}}.
\label{eq:mexican_hat_roots}
\end{equation}
For $\sqrt{\mu_0/A}>\gamma$, the lower root is negative
and the condensate contains the origin, having a single
outer boundary. For $\sqrt{\mu_0/A}<\gamma$, both roots
are positive and the Thomas--Fermi volume is a spherical
shell, with inner and outer radii given by
\begin{equation}
R_{\rm in}^2=\gamma-\sqrt{\frac{\mu_0}{A}},
\qquad
R_{\rm out}^2=\gamma+\sqrt{\frac{\mu_0}{A}}.
\label{eq:mexican_hat_shell_radii}
\end{equation}

Thus, the same trapping potential continuously connects
filled and hollow Thomas--Fermi density distributions.
The filled-to-shell topological transition occurs when
the inner boundary first reaches the origin. We define
$\gamma_c(0)=\sqrt{\mu_0/A}$ at the transition as the
critical $\gamma$ in the absence of dipolar interactions,
similarly to Ref.~\cite{PhysRevA.98.013609}.
From particle-number normalization
(Appendix~\ref{app:nondipolar}), we obtain
\begin{equation}
\gamma_c(0)=\frac12
\left(\frac{35gN}{8\pi A}\right)^{2/7}.
\label{eq:topological_transition_nondipolar}
\end{equation}

\subsection{Energy minimization numerical procedure}

Throughout this work, numerical solutions of the Thomas-Fermi equation~(\ref{eq:TF}) serve as the quantitative reference for our perturbative analysis. We briefly present the numerical procedure below.

Under axial symmetry, the density is represented on a two-dimensional \((\rho,z)\) grid and the Thomas--Fermi energy functional is
\begin{equation}
E[n]
=
\int d^3r\,
\left[
V_{sh}(\mathbf r)n(\mathbf r)
+\frac{g}{2}n^2(\mathbf r)
+\frac{1}{2}n(\mathbf r)\Phi_{\rm dd}(\mathbf r)
\right],
\end{equation}
with \(n(\mathbf r)\geq0\) and \(\int d^3r\,n(\mathbf r)=N\). 

The dipolar mean field is evaluated in momentum space where the convolution becomes a multiplication. Exploiting axial symmetry, we use a Hankel transform in the radial direction and a Fourier transform along the polarization axis, such that
\begin{equation}
\widetilde{\Phi}_{\rm dd}(k_\rho,k_z)
=
g\epsilon_{\rm dd}
\left(
3\frac{k_z^2}{k_\rho^2+k_z^2}-1
\right)
\widetilde n(k_\rho,k_z).
\end{equation}
The inverse transform then provides \(\Phi_{\rm dd}(\rho,z)\) on the real space.

The ground-state density is obtained by minimizing the energy on the grid. The functional derivative
\begin{equation}
\frac{\delta E}{\delta n}
=
V+gn+\Phi_{\rm dd}[n]
\end{equation}
determines the first-order change in energy under a small density
variation $\delta n(\mathbf r)$. To decrease the energy, we choose
this variation in the opposite direction of the functional derivative,
\begin{equation}
\delta n_k(\mathbf r)
=
-\tau\left.\frac{\delta E}{\delta n(\mathbf r)}\right|_{n=n_k},
\end{equation}
where $\tau>0$ is a sufficiently small step size. The trial density
is then obtained as
\begin{equation}
n_k^{\rm trial}
=
n_k+\delta n_k
=
n_k-\tau\left(V+gn_k+\Phi_{\rm dd}[n_k]\right).
\end{equation}

After each step, positivity and particle-number conservation are enforced through
\begin{equation}
n_{k+1}(\mathbf r)
=
\left[n_k^{\rm trial}(\mathbf r)-\lambda_k\right]_+,
\end{equation}
where $\lambda_k$ is determined at each iteration by the normalization condition
$\int d^3r\,n_{k+1}(\mathbf r)=N$.
At convergence, the density satisfies the usual dipolar Thomas-Fermi relation.
\begin{equation}
n(\mathbf r)
=
\frac{1}{g}
\left[
\mu
-
V(\mathbf r)
-
\Phi_{\rm dd}(\mathbf r)
\right]_+ .
\end{equation}

The calculation is initialized from the Thomas-Fermi solution at \(\epsilon_{\rm dd}=0\). To improve numerical stability at stronger dipolar interactions, \(\epsilon_{\rm dd}\) is then increased gradually, using the converged density at each step as the initial condition for the next. The iterations are stopped when the relative change in the density falls below a prescribed tolerance.

\subsection{The perturbative approach}\label{sec:pert}

Besides obtaining the density distributions numerically, we also apply a perturbative approach to the ground-state density distribution of the dipolar quantum gas in the shell trapping potential, in order to gain physical insight into the mechanisms underlying the deformation of the condensate boundaries and the shift of the hollowing transition.

The dipolar interaction enters the Thomas-Fermi equation through the product
of the dimensionless coupling strength $\epsilon_{dd}$ and a linear functional of the
density. It is therefore convenient to factor out the coupling and write
\begin{equation}
\Phi_{\mathrm{dd}}[n](\rr)
=
\edd\,\mathcal D[n](\rr),
\label{eq:Ddef}
\end{equation}
where $\mathcal D$ denotes the dipolar operator and is given by (see Appendix \ref{app:electrostatic} for the derivation)

\begin{equation}
\mathcal D[n](\rr)
=
-g\, n
-
3g\,\partial_z^2\phi
\label{eq:Phi_electrostatic1}
\end{equation}
with $\phi$ an electrostatic-like potential defined in Eq.~(\ref{eq:newtonian_potential}).

We then introduce the
Thomas-Fermi field

\begin{equation}
U(\rr)
=
\mu-V(\rr)-\edd\,\mathcal D[n](\rr),
\label{eq:Udef}
\end{equation}
such that the density is recovered as
\begin{equation}
n(\rr)=\frac{[U(\rr)]_+}{g}.
\label{eq:density_from_U}
\end{equation}
In this form, the boundary of the condensate is determined by $U=0$, while
the density vanishes identically wherever $U<0$.

We construct the solution as a perturbative expansion in the dipolar coupling,
\begin{align}
U(\rr)
&=
\sum_{k=0}^{\infty}
\edd^k U_k(\rr),
\label{eq:U_expansion}
\\
\mu
&=
\sum_{k=0}^{\infty}
\edd^k \mu_k,
\label{eq:mu_expansion}
\\
n(\rr)
&=
\sum_{k=0}^{\infty}
\edd^k n_k(\rr).
\label{eq:n_expansion}
\end{align}
Substituting Eqs.(\ref{eq:U_expansion})--(\ref{eq:n_expansion}) into
Eq.(\ref{eq:Udef}) gives
\begin{equation}
\sum_{k=0}^{\infty}\edd^k U_k
=
\sum_{k=0}^{\infty}\edd^k\mu_k
-
V
-
\sum_{k=0}^{\infty}
\edd^{k+1}\mathcal D[n_k].
\label{eq:perturbative_substitution}
\end{equation}
Since this identity must hold order by order in $\edd$, the coefficients of
each power of the coupling can be equated independently. At zeroth order we recover the non-dipolar Thomas-Fermi field
\begin{equation}
U_0(\rr)=\mu_0-V(\rr),
\label{eq:U0}
\end{equation}
while all higher orders satisfy
\begin{equation}
U_k(\rr)
=
\mu_k-\mathcal D[n_{k-1}](\rr),
\qquad
k\geq1.
\label{eq:perturbative_recurrence}
\end{equation}

Equation (\ref{eq:perturbative_recurrence}) is the basic recurrence relation
of the perturbative construction. Its one-step character follows directly
from the linearity of the dipolar interaction in the density and from the
single explicit power of $\edd$ multiplying the dipolar operator. Once
$n_{k-1}$ and $\mu_k$ are known, the field $U_k$ therefore follows directly.

In order to illustrate, we calculate the leading order correction to the Thomas-Fermi field $U_1$ due to the dipolar interaction. The detailed calculation is shown in the Appendix~\ref{firstorder}.

The first-order field is
\begin{equation}
U_1
=
\mu_1-\mathcal D[n_0].
\label{eq:U1_recurrence_radial1}
\end{equation}

Particle-number conservation at first order in a radially symmetric trapping potential $V(\rr)=V(r)$ implies that $\mu_1=0$ and equation~(\ref{eq:U1_recurrence_radial1}) reduces to
\begin{equation}
U_1=-\mathcal D[n_0].
\label{eq:U1_minus_D1}
\end{equation}

Hence
\begin{equation}
U_1
=
g n_0
+
3g\,\partial_z^2\phi_0,
\label{eq:U1_n_phi2}
\end{equation}
which reduces, after some manipulation, to

\begin{equation}
U_1(r,\theta)
=
2g
\left[
-n_0(r)
+
\frac{3M_0(r)}{r^3}
\right]
P_2(\cos\theta)
\label{eq:U1_general}
\end{equation}
with
\begin{equation}
M_0(r)
=
\int_0^r
\dd s\,s^2 n_0(s)
\label{eq:M0_definition1}
\end{equation}
and $P_2$ the second Legendre polynomial.

Equation~(\ref{eq:U1_general}) is the general first-order dipolar
correction for a radial Thomas--Fermi state, extending the result
obtained by Pethick and Smith for harmonic confinement
\cite{PethickSmith2008} to arbitrary radial trapping potentials.
The result shows explicitly that the dipolar interaction generates
an angular response at first order proportional to the second
Legendre polynomial $P_2$, while the radial factor is controlled
by the density enclosed between the origin and the observation point.

As expected for a perturbative approach, quantitative accuracy
is greatest at small $\edd$, with increasing deviations from
the numerical solution at stronger dipolar interactions. Its main value, however, lies in the physical insight it provides,
allowing us to identify and understand the leading-order
mechanisms underlying the effects of dipolar interactions. A quantitative comparison with the numerical density profiles
is presented in Appendix~\ref{density},
Fig.~\ref{fig:density_global_error}.

\section{Results}

\subsection{Density distribution geometry}

In what follows, we calculate all results for $N= 10^4$ $^{164}$Dy atoms in a trap with characteristic length $L_{0}= 1 \mu m$, defined as the full width of the non-dipolar ground state for $\gamma=0$. 

\begin{figure*}
    \centering
    \includegraphics[width=\textwidth]
    {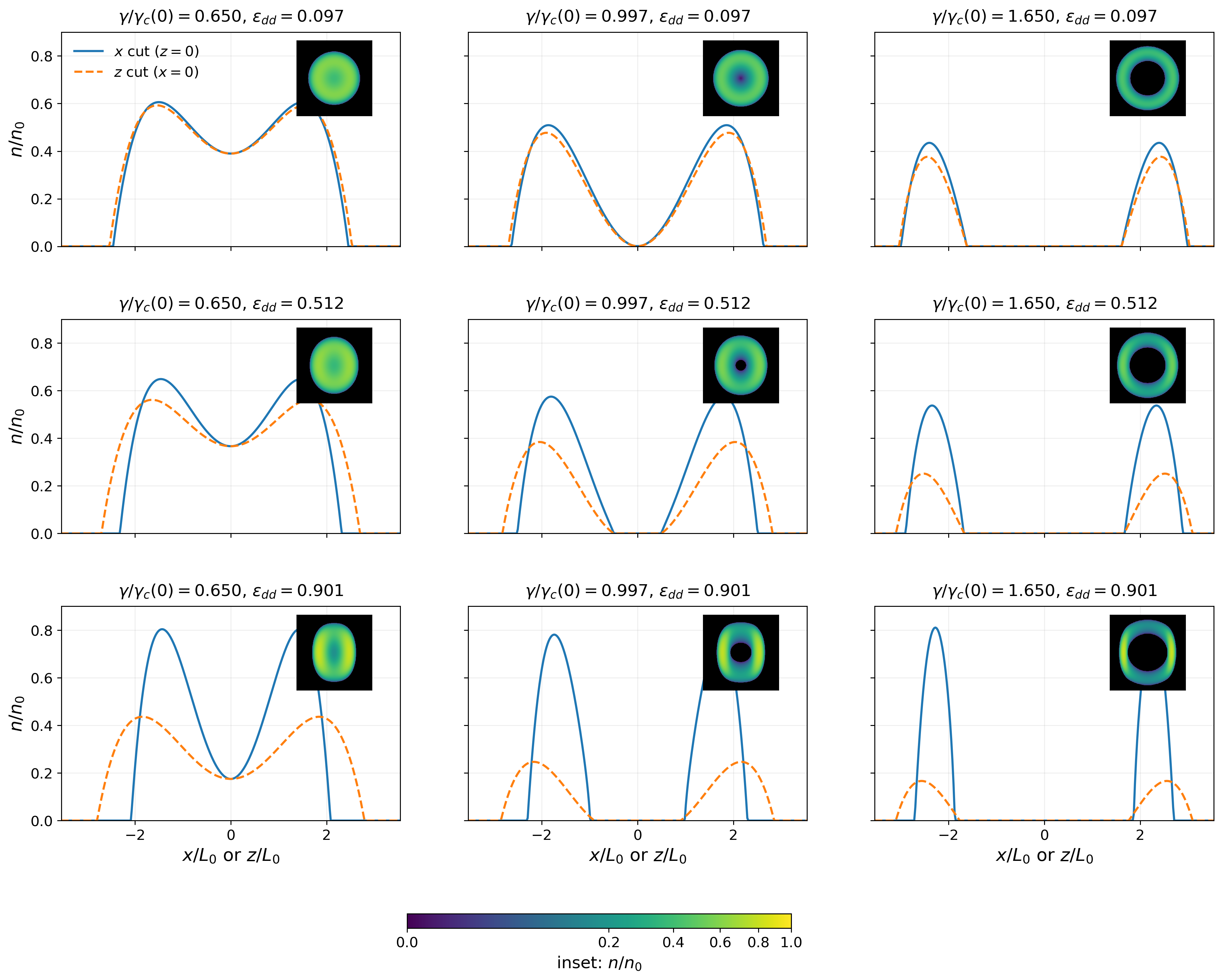}
    \caption{
        Numerical Thomas--Fermi density profiles for a dipolar
        condensate in a Mexican-hat potential at fixed contact
        coupling \(g\). Rows correspond to
        \(\epsilon_{\mathrm{dd}}\approx 0.1,\,0.5,\,0.9\), and columns
        to \(\gamma/\gamma_c(0)\approx 0.65,\,1.00,\,1.65\).
        Solid blue and dashed orange curves show the transverse
        \(n(x,0)\) and longitudinal \(n(0,z)\) cuts, respectively.
        All densities are normalized by the same reference peak
        \(n_0\), obtained at \(\gamma=0\) and
        \(\epsilon_{\mathrm{dd}}=0\).
        Insets show the corresponding density distributions
        in the \(x\)-\(z\) plane.
        Distances are expressed in units of the characteristic
         length $L_{0}$.
        Here, \(\gamma_c(0)\) denotes the contact-only
        topological-transition parameter.
    }
    \label{fig:tf-density-cuts-fixed-g}
\end{figure*}

Figure~\ref{fig:tf-density-cuts-fixed-g} presents representative snapshots of the density distribution of a dipolar Bose--Einstein condensate (BEC) confined in a shell-shaped trapping potential (Eq.\ref{eq:mexican_hat}). The rows (top to bottom) correspond to weak ($\epsilon_{dd}=0.097$), intermediate ($\epsilon_{dd}=0.512$), and strong ($\epsilon_{dd}=0.901$) dipolar interaction strengths. The columns (left to right) show increasing values of the dimensionless ratio $\gamma/\gamma_c(0)$ (Eq.\ref{eq:topological_transition_nondipolar}), which parametrizes the progressive hollowing of the confinement, spanning from configurations below the non-dipolar topological-transition point at $\gamma/\gamma_c(0)=1$ to the thin-shell limit. In each panel, the inset displays the central-plane density profile $n(x,0,z)$, together with one-dimensional cuts along the polarization axis $z$ (dashed orange line) and along the transverse direction $x$ (solid blue line).

Several systematic trends are apparent in Fig.\ref{fig:tf-density-cuts-fixed-g}: (i) as the DDI strength increases (top to bottom), the condensate exhibits the expected magnetostriction, i.e., an enhanced elongation along the polarization direction \cite{PhysRevLett.95.150406}. (ii) As the trap is tuned from a filled to a hollow geometry (left to right), dipolar interactions promote an earlier onset of the topological transition: the emergence of an inner boundary and associated central low-density (effectively zero-density) region occurs already at $\gamma/\gamma_c(0)<1$, and this hollow region becomes more pronounced for larger $\epsilon_{dd}$, with an increased hole size for strong dipolar coupling. (iii) As the condensate approaches the thin-shell regime, the density redistributes toward the equatorial region of the shell, leaving the north and south poles depleted, in agreement with previously reported behavior \cite{Diniz:2020aa, PhysRevA.85.053631}.

\begin{figure*}
    \centering
    \includegraphics[width=\textwidth]{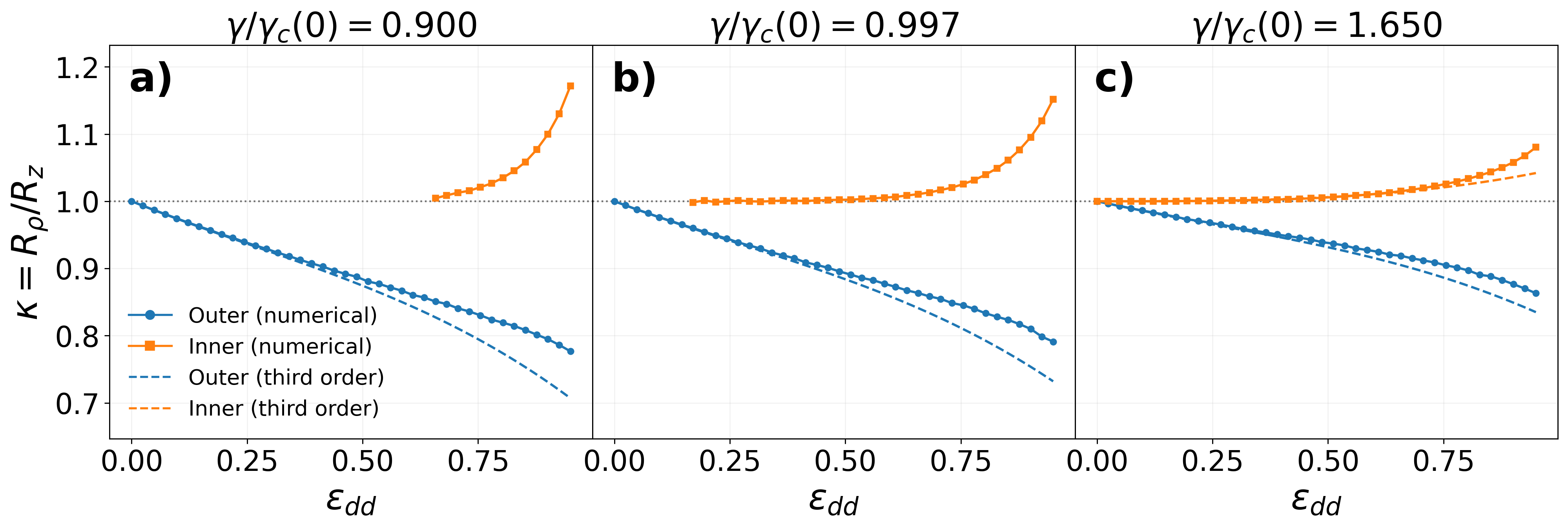}
    \caption{Aspect ratios of the outer (blue circles) and inner (orange squares) surfaces as a function of the dipolar strength $\epsilon_{dd}$ for $\gamma/\gamma_c(0)$ equal to (a) 0.900, (b) 0.997 and (c) 1.650 . The inner aspect ratio can only be computed for $\epsilon_{dd}\geq\ \epsilon_{crit}$ where the density first develops a zero at the center. Dashed lines show the third-order perturbative predictions. For the inner aspect ratio, the expansion of $R_{\rm in}(\theta)$ requires a preexisting density hole at $\epsilon_{dd}=0$ and thus applies only to panel (c).}
    \label{fig:aspect-ratio}
\end{figure*}

An interesting aspect of the density distribution is that the inner and outer surfaces differ both in shape and in
their response to dipolar interactions, in strong contrast to the non-dipolar case \cite{PhysRevA.98.013609} where all boundaries are spherical. 

Figs.\ref{fig:aspect-ratio}(a)-(c) show the inner and outer aspect ratios $\frac{R_{\rho}}{R_z}$  of the density distribution for different values of $\gamma/\gamma_c(0)$. The outer boundary becomes increasingly prolate, in the sense that it is elongated along the polarization direction, at an approximately constant rate as $\epsilon_{dd}$ increases. By contrast, the inner boundary remains nearly spherical over a broad range of dipolar strengths, eventually developing an increasingly pronounced oblate deformation. For initially filled configurations, the hole in the density emerges only above a critical $\epsilon_{crit}$ that depends on the trapping parameter $\gamma$.

Not only do the dimensions of the inner and outer boundaries display strikingly different behavior, but their shapes also differ. The inner boundary is, to a very good approximation, an ellipsoid, while the outer boundary displays strong non-ellipsoidal deformations. Both the evolution of the aspect ratio and the shape of the outer and inner boundaries can be captured through the perturbative treatment of Sec.~\ref{sec:pert} with good accuracy. In what follows, we discuss these results briefly. For details, see Appendix~\ref{boundary}. 

In short, the Thomas--Fermi boundary is defined by the condition
\begin{equation}
U(R(\theta),\theta)=0.
\label{eq:boundary_condition}
\end{equation}
For a radial non-dipolar reference density distribution, the unperturbed boundary is spherical,
with radius $R_0$ satisfying
\begin{equation}
U_0(R_0)=0.
\label{eq:unperturbed_boundary}
\end{equation}
We expand the boundary position in powers of the dipolar coupling,
\begin{equation}
R(\theta)
=
R_0
+
\edd R_1(\theta)
+
\edd^2 R_2(\theta)
+\cdots.
\label{eq:R_expansion}
\end{equation}

For an initially hollow condensate, the perturbative analysis
(see Appendix~\ref{boundary}) yields the following expressions
for the inner and outer boundaries, retaining only the leading
terms relevant to their angular deformation:

\begin{equation}
\begin{aligned}
R_{\rm out}(\theta)
&\sim b+\edd A_2P_2(\cos\theta),\\
R_{\rm in}(\theta)
&\sim a+\edd^2 B_0
+\edd^3 C_2P_2(\cos\theta),
\end{aligned}
\label{eq:leading_surfs}
\end{equation}
with $a$, $b$, $A_2$, $B_0$ and $C_2$ constants arising from the perturbative expansion.

Remarkably, while the outer surface develops a quadrupolar anisotropy already at first order, the inner surface remains completely unaffected at first order, responds isotropically at second order, and can develop its first anisotropic deformation only at third order. This delayed response arises from multipolar cancelations of the DDI field inside the density void. Indeed, the spherical reference density produces no dipolar field inside the cavity, whereas its first-order quadrupolar correction generates a spatially uniform field, which can modify the cavity size without deforming it (see Appendix~\ref{boundary}). This perturbative hierarchy is universal for any radial trapping potential that produces an initially hollow condensate.

The direction of this deformation, however, is not
universal and depends on the radial trapping potential.
For the quartic trap considered here, the inner boundary
becomes oblate, although other radial potentials may
produce a prolate deformation.


To characterize the boundary geometry, it is convenient to consider the inverse-square radius $1/R^2(\theta)$, whose angular dependence provides a simple criterion for identifying deviations from ellipsoidal shapes. Indeed, for an axisymmetric ellipsoid with transverse and longitudinal radii $R_\perp$ and $R_z$, respectively,
\begin{equation}
\frac{1}{R^2(\theta)}
=
\frac{\sin^2\theta}{R_\perp^2}
+
\frac{\cos^2\theta}{R_z^2}.
\label{eq:ellipsoid_Rinv2}
\end{equation}
This expression contains only the $P_0$ and $P_2$ Legendre
components. Consequently, the presence of $P_4$ or higher
angular components in $1/R^2(\theta)$ provides a direct
measure of deviations from ellipsoidal geometry.

It is worth noting that, although the perturbative coefficients of
$1/R^2(\theta)$ differ from those of $R(\theta)$, they
follow directly from the latter, preserving the leading
perturbative hierarchy of both boundaries. For instance,
retaining only the relevant terms for the inner surface in Eq.(\ref{eq:leading_surfs}),
\begin{equation}
\frac{1}{R_{\rm in}^2(\theta)}
\sim \frac{1}{a^2}\left[
1-\frac{2B_0}{a}\edd^2
-\frac{2C_2}{a}\edd^3P_2(\cos\theta)
\right].
\end{equation}
Thus, the leading anisotropy remains quadrupolar and
can appear only at third order, whereas non-ellipsoidal
$P_4$ contributions are absent up to and including third order
(see Appendix~\ref{boundary}).

To quantify these deviations in the numerical TF solutions,
we normalize the inverse-square radius by its non-dipolar value,
\begin{equation}
\mathcal R(\theta)
\equiv
\left[\frac{R_0}{R(\theta)}\right]^2
=
\sum_{\ell}c_\ell P_\ell(\cos\theta),
\label{eq:boundary_multipole_expansion}
\end{equation}
where $R_0$ is the corresponding non-dipolar boundary
radius and the coefficients $c_\ell$ are obtained by directly projecting the numerically determined boundary profiles onto Legendre polynomials.

\begin{figure}[t]
    \centering
    \includegraphics[width=\columnwidth]{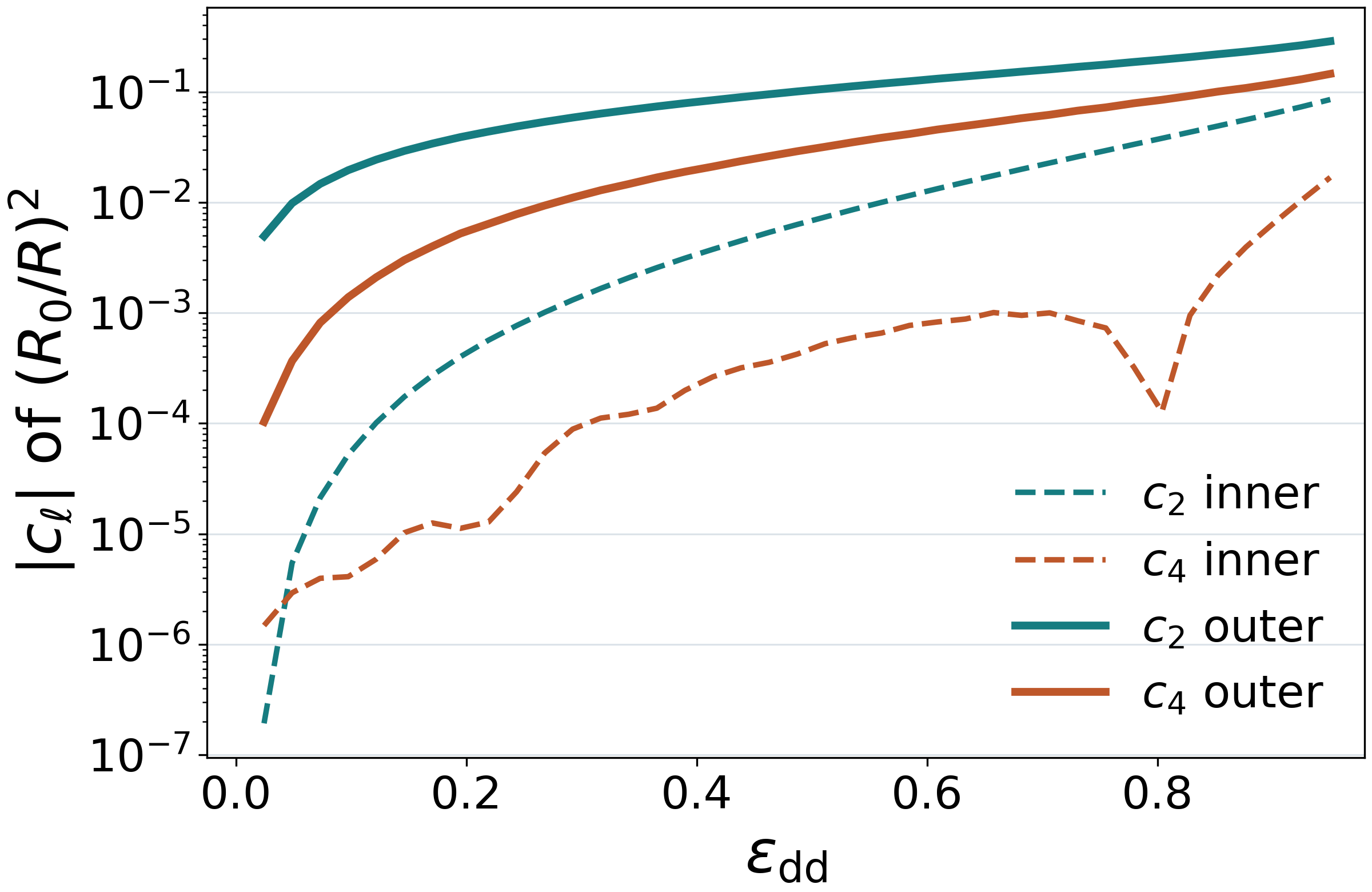}
    \caption{Magnitudes of the Legendre coefficients $c_2$ and
    $c_4$ of $[R_0/R(\theta)]^2$ as a function of the dipolar interaction
    strength $\epsilon_{\mathrm{dd}}$, extracted from numerical
    Thomas--Fermi solutions at $\gamma/\gamma_c(0)\simeq 1.60$.
    Thick solid lines denote the coefficients for the outer boundary, and dashed lines denote
    the coefficients for the inner boundary. The kink in the inner-boundary $|c_4|$ curve near $\edd\simeq0.8$ arises from a sign change in $c_4$, which appears as a sharp dip on the semilogarithmic scale.}
    \label{fig:boundary_multipoles}
\end{figure}

Consistent with the perturbative hierarchy described above,
Fig.~\ref{fig:boundary_multipoles} shows that the inner boundary
remains nearly spherical at weak dipolar coupling, with $c_2$
as its dominant anisotropic coefficient.
Although initially small, $c_2$ becomes appreciable at stronger
dipolar interactions. In fact, by $\edd\simeq0.9$, it approaches
$10^{-1}$, whereas $c_4$ remains of order $10^{-2}$.
Thus, the inner boundary evolves from a nearly spherical
shape while maintaining $|c_2|\gg|c_4|$ at appreciable
dipolar coupling, indicating that it is very well
approximated by an ellipsoid.

The outer inverse-square radius $\mathcal R_{\rm out}(\theta)$
shows a markedly different hierarchy. The quadrupole $c_2$
is large, but at strong coupling $c_4$ becomes comparable,
giving $|c_2|\sim|c_4|$. Since $P_4$ is the leading
correction beyond ellipsoidal geometry, this indicates
significant non-ellipsoidal deformations of the outer boundary.

For both boundaries, $c_0$ remains of order unity.
Higher-order coefficients, including $c_6$ and beyond,
were also evaluated but are progressively smaller,
so that only coefficients up to $c_4$ are shown.

\subsection{Characterization of the hollowing transition}

We now examine two aspects of the hollowing transition:
how dipolar interactions promote central density depletion
and shift the onset of hole formation, and how the resulting
hole modifies the multipolar structure of the Thomas-Fermi
solution. We begin with the topological transition.

\subsubsection{Dipolar shift of the hollowing transition}


The appearance of an internal boundary in the density distribution
marks a change in the topology of the system
\cite{PhysRevA.98.013609}. In this case, the topological
transition is directly associated with the formation of a
central density void. The absence of a first-order dipolar correction
at the inner boundary has a counterpart in the hollowing
transition itself. Indeed, for a spherically symmetric reference
state, the first-order dipolar field also vanishes at the trap
center, so that the leading shift of the transition arises
at second order.

\begin{figure}
\centering
\includegraphics[width=\columnwidth]{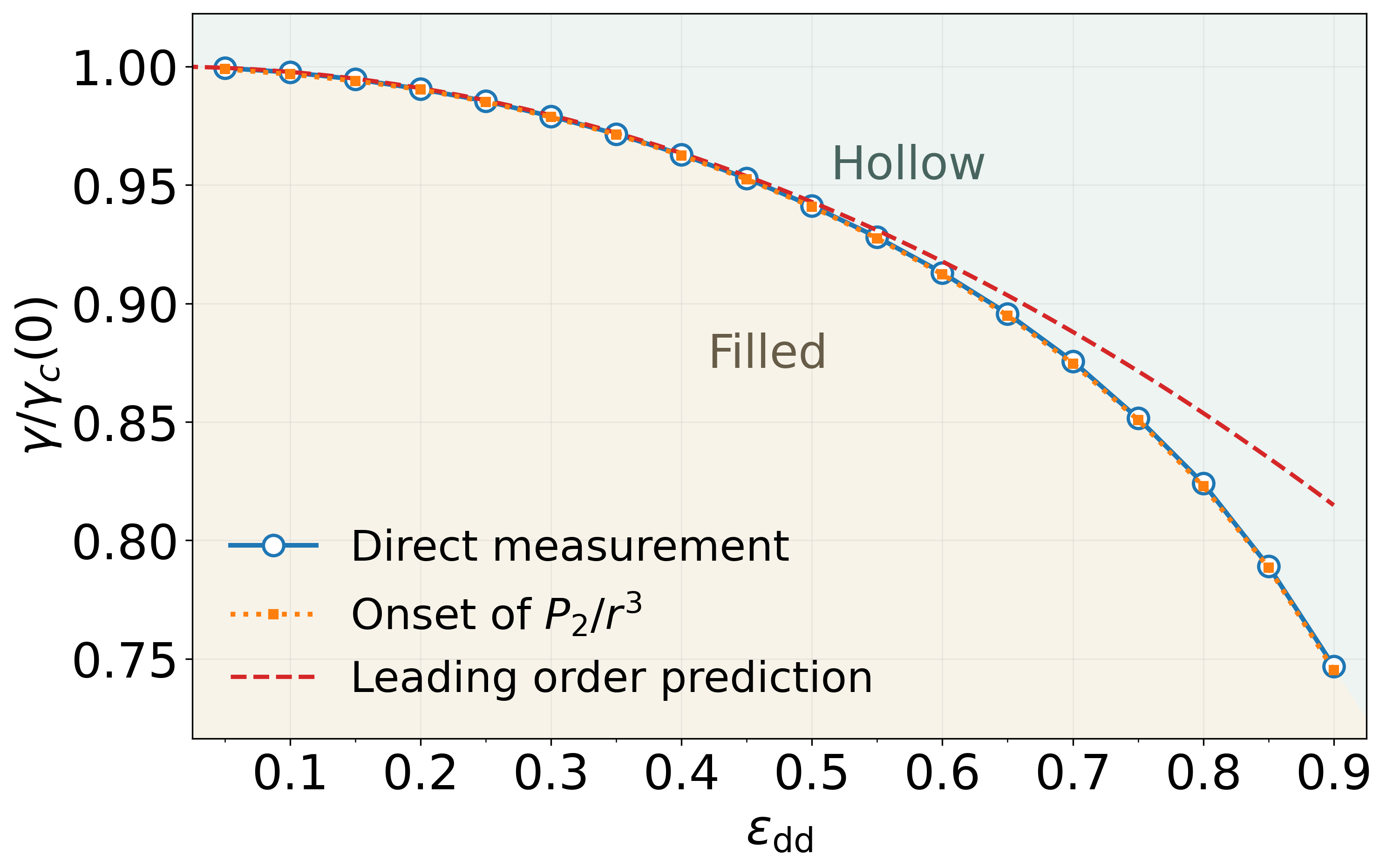}
\caption{
Filled-to-shell transition in the shell trap as a function of the
dipolar interaction strength. Blue open circles locate the transition directly
from the geometric condition $U(0)=0$, while orange squares locate the onset
of the irregular $P_2/r^3$ contribution in the numerical density. The red dashed line shows the simplified second-order perturbative prediction of Eq.\ref{eq:gamma_critical_simplified}. The transition parameter
is normalized by its non-dipolar value $\gamma_c(0)$.
}
\label{fig:topological_irregular_transition}
\end{figure}

To characterize this effect, we determine from the numerical
density profiles the critical pair
$(\gamma/\gamma_c(0),\edd)$ at which the density first
vanishes at the center of the trap. Figure~\ref{fig:topological_irregular_transition}
shows the critical ratio $\gamma_c(\edd)/\gamma_c(0)$
as a function of $\edd$, separating the filled configurations
from those containing a central hole. The results clearly
show that dipolar interactions favor the formation of a hole,
shifting the hollowing transition to smaller values of
$\gamma$ compared to the non-dipolar case.

This shift is predominantly driven by the repulsive
dipolar field at the trap center, which favors a density depletion in addition to the trapping effect. Indeed, expanding the transition condition
$U(0)=0$ to second order in $\edd$ gives
\begin{equation}
gn_0(0)+\edd^2
\left[\mu_2-\mathcal D[n_1](0)\right]=0,
\end{equation}
where the linear correction vanishes by spherical
symmetry. A negative correction therefore anticipates
the hollowing transition. In Appendix~\ref{chemical_potential},
we demonstrate that $\mu_2<0$ for any radial trap,
consistent with the numerical results in
Fig.~\ref{fig:chemical_potential_orders}, while
$\mathcal D[n_1](0)>0$ near the transition.
More generally, we derive the explicit second-order
transition condition for an arbitrary radial trap,
\begin{equation}
gn_0(0)
-\frac{4g\edd^2}{5}
\left[
\bar n_0-n_0(0)
+\frac{3g\bar n_0^2}{2R|V'(R)|}
\right]=0,
\label{eq:general_dipolar_transition2}
\end{equation}
where $R$ and $\bar n_0=3N/(4\pi R^3)$ denote the radius and
mean density of the non-dipolar reference state, respectively. Interestingly, the dipolar contribution at the trap center is attractive when $n_0(0)>\bar n_0$ and repulsive when $n_0(0)<\bar n_0$, as found near the hollowing transition.

For the quartic trap considered here, the repulsive
dipolar contribution accounts for approximately $90\%$
of the total second-order correction, as shown in
Appendix~\ref{dipolar_enhance}. Neglecting the smaller
chemical-potential contribution and evaluating the
remaining reference quantities near $\gamma_c(0)$,
we obtain the simple prediction
\begin{equation}
\frac{\gamma_c(\edd)}{\gamma_c(0)}
\simeq 1-\frac{8}{35}\edd^2,
\label{eq:gamma_critical_simplified}
\end{equation}
in good agreement with the numerical transition line
in Fig.~\ref{fig:topological_irregular_transition},
particularly at weak dipolar coupling.

\subsubsection{Emergence of irregular multipoles}

The opening of a density void also changes the analytic structure
of the dipolar Thomas-Fermi solution. This can be understood
through a simple connection with classical electrostatics.
In the Thomas-Fermi approximation, the density is determined by the trapping and interaction potentials.
Consequently, the spatial structure of the dipolar mean field
is directly inherited by the density.

Consider the electrostatic analogy of a hollow spherical
distribution. A hollow sphere can be viewed as a filled sphere
with an additional spherical charge distribution
that cancels the charge inside the cavity. By Gauss's law, the field of this compensating distribution, evaluated outside the cavity, is equivalent to that of a point charge at the origin, regardless of its radial profile. Its Coulomb potential is therefore proportional to $1/r$, and the second axial derivative entering the dipolar operator produces a contribution proportional to $P_2(\cos\theta)/r^3$, precisely the spatial dependence of
the interaction between two aligned point dipoles.

This structure appears explicitly in Eq.~\ref{eq:U1_general}.
For a filled cloud with a polynomial radial density,
$M_0(r)/r^3$ contains only regular polynomial terms.
Once a cavity opens, the finite lower integration limit
$a>0$ introduces a constant contribution to $M_0(r)$,
generating the irregular $P_2/r^3$ term in the first-order
density correction. Its spatial form is thus independent
of the specific radial trap, while its amplitude depends
on the density profile.

Through the self-consistent dipolar interaction, this
first-order contribution generates a hierarchy of
higher-order irregular multipoles, as shown in
Appendix~\ref{app:irregular_multipoles}.
The density thus acquires the schematic structure

\begin{equation}
\begin{aligned}
n(r,\theta)=n_{\rm reg}(r,\theta)
&+\frac{A_2}{r^3}P_2(\cos\theta)\\
&+\left(\frac{A_4}{r^3}+\frac{B_4}{r^5}\right)
P_4(\cos\theta)+\cdots.
\end{aligned}
\end{equation}

This irregular structure may influence physical observables
that depend on the spatial density distribution, such as collective excitations for instance, potentially
revealing distinctive features of hollow dipolar condensates.

In order to validate this interpretation, we identify the onset
of the $P_2/r^3$ contribution in the numerically obtained TF density. For this purpose, we project the numerical density onto $P_2(\cos\theta)$ and fit the resulting radial profile to a linear combination of $r^{-3}$ and $r^n$, with even $n$ ranging from 2 to 8. Once the $r^{-3}$ contribution rises above the numerical noise floor, its growth is fitted to estimate the onset of the irregular component. The corresponding transition line
(orange squares in Fig.~\ref{fig:topological_irregular_transition})
agrees closely with the geometric criterion $U(0)=0$
(open blue circles), as expected from the electrostatic argument.

\section{Conclusions}

We have studied the ground state of a dipolar Bose--Einstein condensate in a shell-shaped trap. By means of both numerical and perturbative approaches, we were able to identify and determine the parameters for the topological hollowing transition from a filled sphere to a shell. This transition is favored by the enhancement of the DDI strength. We have shown that the leading shift of the transition is quadratic in the dipolar interaction strength and arises predominantly from the repulsive dipolar field at the trap center, with an additional contribution from the reduction of the chemical potential.

As the condensate evolves from a filled cloud to a thin shell, we have confirmed effects such as magnetostriction as well as the accumulation of particles around the equatorial region, leading to density depletion at the poles.

Using the perturbative approach, we were able to explain the strikingly different responses of the inner and outer boundaries to dipolar interactions. The key to this difference lies in the multipolar structure of the dipolar field inside the cavity. A spherically symmetric density distribution produces no dipolar field in the cavity, while its first-order quadrupolar correction generates a spatially uniform field therein. Consequently, anisotropic deformations of the inner surface are suppressed up to and including second order, irrespective of the specific radial trapping potential. For the quartic trap considered here, the inner surface develops an oblate deformation while remaining nearly ellipsoidal, whereas the outer surface exhibits significant deviations from ellipsoidal geometry.

We have also shown that the formation of a central cavity modifies the multipolar structure of the density distribution through the emergence of irregular multipoles. These results provide a natural starting point for the investigation of collective excitations in shell-shaped dipolar condensates, where the distinct responses of the two boundaries and the multipolar structure of the equilibrium density may play an important role.

A few discussions are left for the Appendixes, including the electrostatic representation of the dipolar field, the perturbative expansion of the density and its associated surface contributions, the leading correction to the chemical potential, the perturbative shift of the hollowing transition, and the multipolar structure underlying the deformation of the Thomas--Fermi boundaries.

\section*{Data availability}

The numerical data supporting the findings of this work are publicly available on Zenodo~\cite{de_castro_diniz_2026_25308303}. The computational codes of this article will be made available once the current research plan is completed, expected by August 2027. More information are available from the authors upon reasonable request.

\section*{AI use disclosure}

The authors used ChatGPT and Codex (OpenAI, GPT Sol 6.2 and GPT Astra 6.3) to assist with analytical derivations, numerical code development and discussion of physical mechanisms. The authors directed the use of these tools, reviewed and verified the analytical and numerical results, and take full responsibility for the scientific content of the manuscript.

\section*{CONFLICTS OF INTEREST}
Authors declare no conflict of interest.

\begin{acknowledgments}
PCD acknowledges the support of FAPESP scholarship 2026/16102-7, EALH acknowledges support from FAPESP grant 2025/14487-6 and the support of Center of Quantum Science and Technology of the University of São Paulo. 
\end{acknowledgments}

\appendix

\section{Non-dipolar Thomas--Fermi reference state}
\label{app:nondipolar}

We summarize here the properties of the non-dipolar
Thomas--Fermi state that serve as a reference for
the perturbative construction. For the quartic potential
in Eq.~(\ref{eq:mexican_hat}), the density is
\begin{equation}
n_0(r)=\frac{1}{g}
\left[\mu_0-A(r^2-\gamma)^2\right]_+.
\end{equation}

The occupied region is bounded by the roots of
$V(r)=\mu_0$. Denoting the inner and outer radii
by $a$ and $b$, respectively, we have
\begin{equation}
b^2=\gamma+\sqrt{\frac{\mu_0}{A}},
\qquad
a^2=\gamma-\sqrt{\frac{\mu_0}{A}},
\end{equation}
where the expression for $a$ applies to hollow
configurations. For filled condensates, $a=0$,
and we denote the outer radius by $R=b$.

The non-dipolar chemical potential is fixed by particle-number
conservation. To this end, we consider the enclosed radial mass
$M_0(r)=\int_0^r \dd s\,s^2n_0(s)$, introduced in
Eq.~(\ref{eq:M0_definition1}). Since the density is polynomial
within the occupied region, integration gives
\begin{equation}
\begin{aligned}
gM_0(r)
&=\frac{\mu_0-A\gamma^2}{3}(r^3-a^3)\\
&+\frac{2A\gamma}{5}(r^5-a^5)
-\frac{A}{7}(r^7-a^7),
\end{aligned}
\label{eq:M0_polynomial}
\end{equation}
for $a\leq r\leq b$. By construction, $M_0(a)=0$, while
the total particle number is simply $N=4\pi M_0(b)$.
This normalization condition determines $\mu_0$ for both
filled and hollow configurations.
The corresponding Thomas--Fermi volume and
mean density are
\begin{equation}
\mathcal V_{\rm TF}=\frac{4\pi}{3}(b^3-a^3),
\qquad
\bar n_0=\frac{N}{\mathcal V_{\rm TF}}.
\end{equation}

For a hollow condensate, the density can also
be written in the factorized form
\begin{equation}
n_0(r)=\frac{A}{g}(r^2-a^2)(b^2-r^2),
\qquad a<r<b.
\end{equation}

\subsection{Filled condensates and the topological transition}

For a filled condensate, the outer boundary
satisfies $\mu_0=A(R^2-\gamma)^2$.
Substituting this relation into the density
gives
\begin{equation}
n_0(r)=\frac{A}{g}
(R^2-r^2)(R^2+r^2-2\gamma).
\label{eq:n0_filled_profile}
\end{equation}
The normalization then simplifies to
\begin{equation}
N=\frac{16\pi A}{105g}R^5(5R^2-7\gamma).
\label{eq:n0_filled_norm}
\end{equation}
In particular, the central density is
\begin{equation}
n_0(0)=\frac{A}{g}R^2(R^2-2\gamma).
\label{eq:n0_central_explicit}
\end{equation}

The non-dipolar topological transition occurs
when the central density first vanishes,
$n_0(0)=0$, which implies
\begin{equation}
R_c^2=2\gamma_c(0).
\end{equation}
Using this condition in the normalization
yields
\begin{equation}
N=\frac{8\pi A}{35g}R_c^7,
\end{equation}
and therefore the critical trapping parameter
is explicitly given by
\begin{equation}
\gamma_c(0)=\frac12
\left(\frac{35gN}{8\pi A}\right)^{2/7}.
\label{eq:critical_gamma_explicit}
\end{equation}

\subsection{Response of the central density}

Finally, we determine how the non-dipolar
central density changes with the trapping
parameter $\gamma$ at fixed particle number.
Differentiating the normalization condition
with respect to $\gamma$, and using the fact
that the density vanishes at the boundary,
gives
\begin{equation}
\frac{d\mu_0}{d\gamma}
=\frac{1}{\mathcal V_{\rm TF}}
\int_{\mathcal V_{\rm TF}}\dd^3r\,
\frac{\partial V}{\partial\gamma}.
\end{equation}

For the quartic potential,
$\partial_\gamma V=2A(\gamma-r^2)$.
In the filled regime, the spatial average of
$r^2$ is $3R^2/5$, so that
\begin{equation}
\frac{d\mu_0}{d\gamma}
=2A\left(\gamma-\frac{3R^2}{5}\right).
\end{equation}

Since $gn_0(0)=\mu_0-A\gamma^2$ for a
filled condensate, we obtain
\begin{equation}
g\frac{dn_0(0)}{d\gamma}
=-\frac{6AR^2}{5}.
\end{equation}
Evaluating this expression at the non-dipolar
critical point, from the filled side, yields
\begin{equation}
g\left.
\frac{dn_0(0)}{d\gamma}
\right|_{\gamma_c(0)}
=-\frac{12A}{5}\gamma_c(0).
\label{eq:n0_central_slope}
\end{equation}

Consequently, the central density near the
transition is, to leading order,
\begin{equation}
gn_0(0)\simeq
\frac{12A}{5}\gamma_c(0)
[\gamma_c(0)-\gamma].
\label{eq:n0_near_transition}
\end{equation}

These results completely specify the non-dipolar
reference state and provide the quantities needed
to evaluate the dipolar corrections to the
chemical potential, density, and topological
transition.

\section{Electrostatic representation of the dipolar field}
\label{app:electrostatic}

The dipolar interaction can be expressed through an
electrostatic potential using Frahm's identity~\cite{Frahm1983},
\begin{equation}
\partial_i\partial_j\frac{1}{r}
=
\frac{3x_ix_j-r^2\delta_{ij}}{r^5}
-\frac{4\pi}{3}\delta_{ij}\delta^{(3)}(\mathbf r),
\end{equation}
where the singular term is understood in the distributional
sense. For dipoles polarized along $z$, this gives
\begin{equation}
\mathcal D[n]=-gn-3g\partial_z^2\phi,
\label{eq:Phi_electrostatic12}
\end{equation}
with
\begin{equation}
\phi(\mathbf r)=\frac{1}{4\pi}
\int d^3r'\frac{n(\mathbf r')}{|\mathbf r-\mathbf r'|},
\qquad
\nabla^2\phi=-n.
\label{eq:newtonian_potential}
\end{equation}

Under axial symmetry, writing
$n=\sum_\ell n_\ell(r)P_\ell(\cos\theta)$ and
$\phi=\sum_\ell\phi_\ell(r)P_\ell(\cos\theta)$,
the solution of Poisson's equation, regular at the origin
and vanishing at infinity, is
\begin{equation}
\begin{aligned}
\phi_\ell(r)=\frac{1}{2\ell+1}\bigg[
&\frac{1}{r^{\ell+1}}
\int_0^r ds\,s^{\ell+2}n_\ell(s)\\
&+r^\ell\int_r^\infty ds\,s^{1-\ell}n_\ell(s)
\bigg].
\end{aligned}
\label{eq:poisson_multipole_solution}
\end{equation}

In regions without density, Poisson's equation reduces to
Laplace's equation, with radial solutions
\begin{equation}
\phi_\ell(r)=A_\ell r^\ell+\frac{B_\ell}{r^{\ell+1}}.
\label{eq:laplace_radial_solution}
\end{equation}
For a hollow condensate, the potential must remain regular
inside the cavity, while both $\phi$ and its radial derivative
are continuous across the boundaries. In particular, for a
shell occupying $a<r<b$, Eq.~\ref{eq:poisson_multipole_solution}
gives, inside the empty cavity,
\begin{equation}
\phi_\ell(r)=\frac{r^\ell}{2\ell+1}
\int_a^b ds\,s^{1-\ell}n_\ell(s),
\qquad r<a.
\end{equation}
Thus, the potential inside the cavity is determined by
the multipole moments of the density in the surrounding shell.

The action of the axial derivative on regular and irregular
solid harmonics is
\begin{equation}
\begin{aligned}
\partial_z^2(r^\ell P_\ell)
&=\ell(\ell-1)r^{\ell-2}P_{\ell-2},\\
\partial_z^2\left(\frac{P_\ell}{r^{\ell+1}}\right)
&=(\ell+1)(\ell+2)\frac{P_{\ell+2}}{r^{\ell+3}}.
\end{aligned}
\end{equation}
Consequently, the monopolar potential inside the cavity
produces no dipolar field, while the quadrupolar potential
$r^2P_2$ produces a spatially uniform field.
The first anisotropic contribution arises from
$\ell=4$, since $\partial_z^2(r^4P_4)=12r^2P_2$.

More generally, for arbitrary radial powers,
\begin{equation}
\partial_z^2(r^pP_\ell)
=r^{p-2}\left(
c^-_{\ell p}P_{\ell-2}
+c^0_{\ell p}P_\ell
+c^+_{\ell p}P_{\ell+2}
\right),
\end{equation}
where
\begin{equation}
\begin{aligned}
c^-_{\ell p}
&=\frac{\ell(\ell-1)(p+\ell+1)(p+\ell-1)}
{(2\ell-1)(2\ell+1)},\\
c^0_{\ell p}
&=\frac{(p-\ell)(p+\ell+1)}{2\ell+1}
\left[
\frac{\ell^2}{2\ell-1}
+\frac{(\ell+1)^2}{2\ell+3}
\right],\\
c^+_{\ell p}
&=\frac{(\ell+1)(\ell+2)(p-\ell)(p-\ell-2)}
{(2\ell+1)(2\ell+3)}.
\end{aligned}
\end{equation}
Terms with negative Legendre indices are omitted.

\section{Density expansion and chemical potential}\label{density}

The perturbative coefficients of the density follow from expanding the positive
part in Eq.~(\ref{eq:density_from_U}) around the zeroth-order field. We write
\begin{equation}
U(\rr)
=
U_0(\rr)
+
\Delta U(\rr),
\qquad
\Delta U
=
\sum_{k=1}^{\infty}
\edd^k U_k,
\label{eq:deltaU}
\end{equation}
and use
\begin{equation}
g\sum_{k=0}^{\infty}\edd^k n_k
= gn = [U]_+ = U\,\Theta(U).
\end{equation}
The zeroth-order density is therefore
\begin{equation}
g n_0 = U_0\Theta[U_0].
\label{eq:n0}
\end{equation}
with reference Thomas--Fermi volume
\begin{equation}
\mathcal{V}_{\mathrm{TF}}
=
\left\{
\rr:\,
U_0(\rr)>0
\right\}.
\label{eq:VTF}
\end{equation}

To expand the positive part, we perform a Taylor expansion of
$\Theta(U_0+\Delta U)$ in the small perturbation $\Delta U$,
using the distributional identity $\Theta'(U_0)=\delta(U_0)$.
This gives
\begin{equation}
[U]_+ = U\Theta(U_0)
+ \frac{(\Delta U)^2}{2}\delta(U_0)
+ \frac{(\Delta U)^3}{6}\delta'(U_0)
+ \cdots.
\label{eq:positive_part_expansion}
\end{equation}
Since $\Delta U$ is itself a power series in $\edd$,
we expand its powers using the multinomial theorem
and collect terms of equal order in $\edd$.
The first orders are
\begin{align}
g n_1
&=
U_1\Theta(U_0),
\label{eq:n1}
\\
g n_2
&=
U_2\Theta(U_0)
+
\frac{1}{2}U_1^2\delta(U_0),
\label{eq:n2}
\\
g n_3
&=
U_3\Theta(U_0)
+
U_1U_2\delta(U_0)
+
\frac{1}{6}U_1^3\delta'(U_0).
\label{eq:n3}
\end{align}

A clear pattern emerges from these expressions. At each order, $n_k$
contains a term proportional to $U_k\Theta(U_0)$, describing the
correction within the unperturbed Thomas-Fermi volume, together with
terms involving products of lower-order fields and derivatives of the
Dirac delta, which are localized at the boundaries. We may therefore
write, schematically,
\begin{equation}
g n_k = U_k\Theta(U_0) + g n_k^{\rm s},
\label{eq:nk_bulk_surface}
\end{equation}
where $n_k^{\rm s}$ collects all surface contributions at order $k$.

The density coefficients play two roles in the perturbative construction:
they determine the dipolar contribution $\mathcal D[n_{k-1}]$ entering
the recurrence for $U_k$, and, through particle-number conservation,
\begin{equation}
N=\int \dd^3r\,n(\rr),
\label{eq:part_conserv}
\end{equation}
allow us to determine the successive coefficients $\mu_k$ of the
chemical potential. Since the total particle number $N$ must remain independent of $\edd$, and $n_0$ is the only term in the density expansion not multiplied by a power of $\edd$, Eq.(\ref{eq:part_conserv}) requires, order by order,
\begin{equation}
\int \dd^3r\,n_0=N,
\qquad
\int \dd^3r\,n_k=0,
\qquad k\geq1.
\label{eq:number_conservation_orders}
\end{equation}
Using directly the basic recurrence relation for $U_k$,
Eq.~(\ref{eq:perturbative_recurrence}), we may write
\begin{equation}
g n_k
=
\left(
\mu_k-\mathcal D[n_{k-1}]
\right)\Theta(U_0)
+
g n_k^{\mathrm{s}}.
\label{eq:nk_bulk_surface2}
\end{equation}
Thus, since the left-hand side of the equation above must vanish
for $k\geq 1$ after integration, we can integrate both sides and isolate $\mu_k$, obtaining
\begin{equation}
\mathcal{V}_{\mathrm{TF}}\cdot\mu_k
=
\int_{\mathcal{V}_{\mathrm{TF}}}
\dd^3r\,\mathcal D[n_{k-1}]
-
g\int
\dd^3r\,n_k^{\mathrm{s}}.
\label{eq:muk_general}
\end{equation}

Equations~(\ref{eq:n1})--(\ref{eq:muk_general}), together with the recurrence
relation in Eq.~(\ref{eq:perturbative_recurrence}), close the perturbative
construction. Starting from $U_0$, each order is obtained sequentially as
\begin{equation}
U_{k-1}
\longrightarrow
n_{k-1}
\longrightarrow
\mu_k
\longrightarrow
U_k.
\label{eq:perturbative_cycle}
\end{equation}
The calculation therefore reduces to repeated applications of the dipolar
operator and of the normalization condition on the fixed reference TF volume.

\subsection{First-order dipolar correction in a radial trap}\label{firstorder}

In the main text, we used the first-order result
$U_1=-\mathcal D[n_0]$. We now justify the vanishing of
$\mu_1$ directly from the general expression
Eq.~(\ref{eq:muk_general}).
At first order, there are no surface contributions,
$n_1^{\rm s}=0$. Moreover, for any radial trapping potential,
$n_0$ is spherically symmetric, so the dipolar field
$\mathcal D[n_0]$ is purely quadrupolar and its angular
average vanishes. Consequently,
\begin{equation}
\mathcal V_{\rm TF} \cdot \mu_1
=
\int_{\mathcal V_{\rm TF}}
\dd^3r\,\mathcal D[n_0]
=0,
\label{eq:mu1eq0}
\end{equation}
which immediately gives
\begin{equation}
\mu_1=0,
\qquad
U_1=-\mathcal D[n_0].
\label{eq:U1_minus_D}
\end{equation}

To derive Eq.~(\ref{eq:U1_general}), we start from
Eq.~(\ref{eq:U1_n_phi2}) and use $\nabla^2\phi_0=-n_0$.
Since $\phi_0$ is radial, we have
\begin{align}
\nabla^2\phi_0
&=
\phi_0''+\frac{2}{r}\phi_0',
\\
\partial_z^2\phi_0
&=
\phi_0''\cos^2\theta
+\frac{\phi_0'}{r}\sin^2\theta.
\end{align}
Combining these expressions gives
\begin{equation}
\frac{U_1}{g}
=
3\partial_z^2\phi_0-\nabla^2\phi_0
=
2\left(\phi_0''-\frac{\phi_0'}{r}\right)
P_2(\cos\theta).
\label{eq:U1_phi_general}
\end{equation}
The isotropic contributions therefore cancel exactly,
leaving a purely quadrupolar correction.

To determine the radial dependence, we use the
monopolar solution of Poisson's equation,
Eq.~(\ref{eq:poisson_multipole_solution}), which gives
\begin{equation}
\phi_0(r)=\frac{M_0(r)}{r}
+\int_r^\infty ds\,s\,n_0(s),
\end{equation}
where $M_0(r)$ is defined in
Eq.~(\ref{eq:M0_definition1}).
Using $M_0'(r)=r^2n_0(r)$, we obtain
\begin{equation}
\phi_0'=-\frac{M_0}{r^2},
\qquad
\phi_0''-\frac{\phi_0'}{r}
=-n_0+\frac{3M_0}{r^3}.
\label{eq:phi_combination_M0}
\end{equation}
Substitution into Eq.~(\ref{eq:U1_phi_general})
recovers the general first-order result,
Eq.~(\ref{eq:U1_general}).

\begin{figure}[t]
    \centering
    \includegraphics[width=\columnwidth]{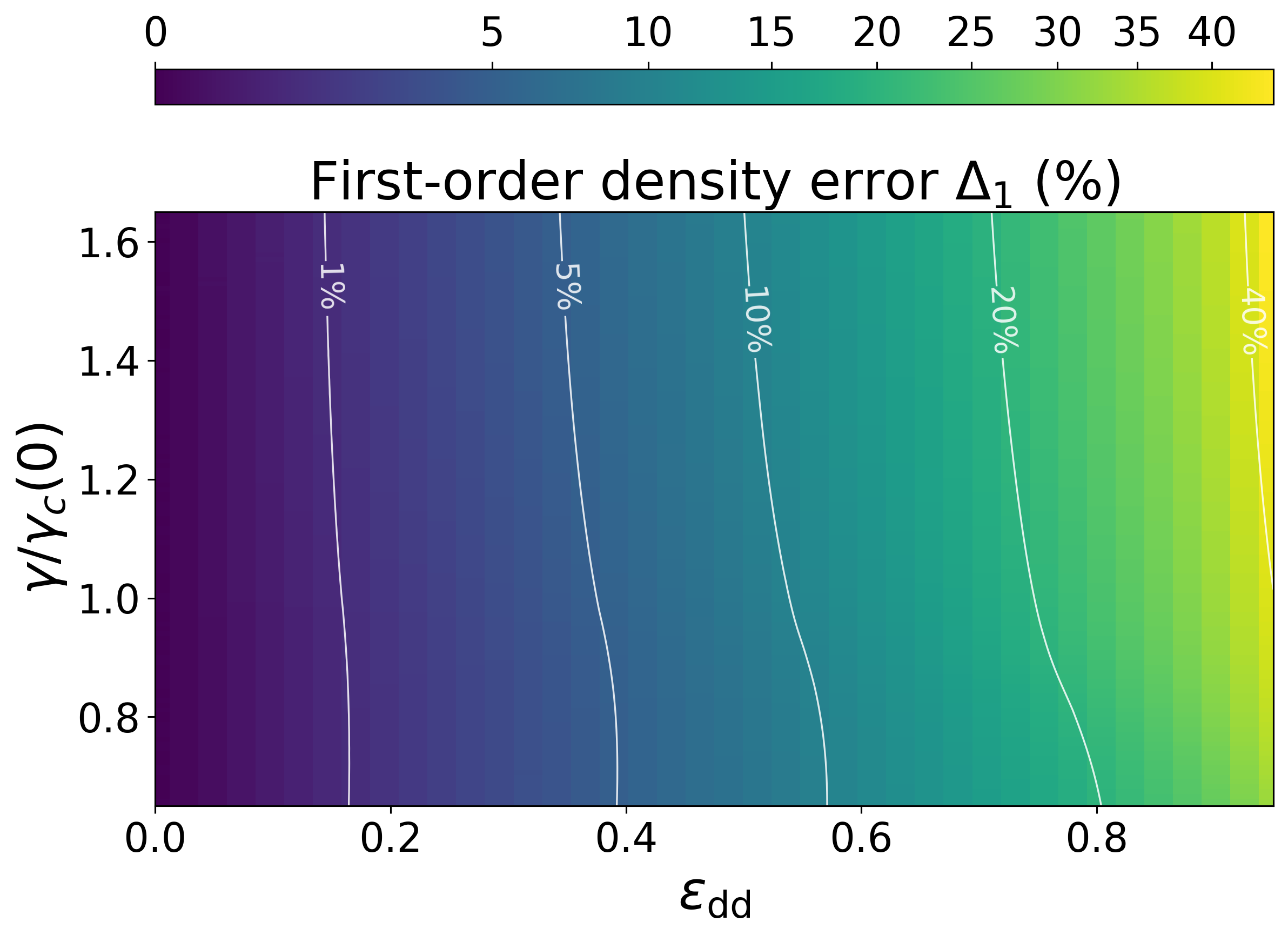}
    \caption{Relative error $\Delta_1$ of the first-order density
    reconstruction against the numerical Thomas--Fermi solution.}
    \label{fig:density_global_error}
\end{figure}

Figure~\ref{fig:density_global_error} shows the global relative
error 

\begin{equation}
\Delta_1=
\left[
\frac{
\displaystyle\int d^3r\,
\left|n^{(1)}(\mathbf r)-n_{\rm TF}(\mathbf r)\right|^2
}{
\displaystyle\int d^3r\,n_{\rm TF}^2(\mathbf r)
}
\right]^{1/2}.
\label{eq:density_global_error}
\end{equation}
of the first-order density reconstruction, expressed as a
percentage and integrated over the three-dimensional volume.
Here, $n_{\rm TF}$ is the numerical reference density and
$n^{(1)}=[U_0+\edd U_1]_+/g$ is the first-order approximation. The nearly vertical constant-error contours
indicate that, over the parameter range considered, the error
depends primarily on $\edd$ and only weakly on $\gamma$,
as expected from a perturbative expansion truncated in
the dipolar coupling.

\subsubsection{Generation of irregular multipoles}
\label{app:irregular_multipoles}

For a hollow condensate occupying $a<r<b$, the enclosed
radial density is
\begin{equation}
M_0(r)=\int_a^r ds\,s^2n_0(s).
\end{equation}
The finite lower integration limit introduces a constant
when the radial density profile is integrated.
Through Eq.~(\ref{eq:U1_general}), this generates a
$P_2/r^3$ contribution to the first-order density.
Its spatial dependence is independent of the radial
trapping potential, while its amplitude depends on
the density profile.

To see how higher-order irregular multipoles arise,
we follow this contribution through the perturbative
recurrence. For a density term $P_2/r^3$ of unity amplitude,
restricted to $a<r<b$, the solution of Poisson's equation
from Appendix~\ref{app:electrostatic} gives
\begin{equation}
\phi(r,\theta)=
\left(
\frac{1}{6r}
-\frac{a^2}{10r^3}
-\frac{r^2}{15b^3}
\right)P_2(\cos\theta).
\end{equation}
Applying the second axial derivative yields
\begin{equation}
\partial_z^2\phi=
\left(
\frac{6}{7r^3}
-\frac{6a^2}{5r^5}
\right)P_4(\cos\theta)+\cdots,
\end{equation}
where the omitted terms belong to lower angular sectors.
Thus, the initial $P_2/r^3$ contribution generates
both $P_4/r^3$ and $P_4/r^5$ at the next perturbative
order. Repeating the procedure gives, schematically,
\begin{equation}
\frac{P_2}{r^3}
\longrightarrow
\left\{
\frac{P_4}{r^3},\frac{P_4}{r^5}
\right\}
\longrightarrow
\left\{
\frac{P_6}{r^3},\frac{P_6}{r^5},
\frac{P_6}{r^7}
\right\}
\longrightarrow\cdots.
\end{equation}
In the absence of special cancellations, this recurrence
generally generates an infinite hierarchy of irregular
multipoles, with coefficients determined by the density
profile and boundary conditions. Whether this hierarchy
admits a closed-form resummation depends on the specific
system.

\subsection{Leading-order correction to the chemical potential}
\label{chemical_potential}

We now calculate the leading dipolar correction to the chemical
potential for a general radial trapping potential. As established
in Eq.~(\ref{eq:mu1eq0}), spherical symmetry implies $\mu_1=0$.
The leading correction is therefore quadratic in the dipolar strength,
\begin{equation}
\mu=\mu_0+\edd^2\mu_2+O(\edd^3).
\end{equation}

Applying $k=2$ to the general normalization condition,
Eq.~(\ref{eq:muk_general}), and using the second-order surface
contribution from Eq.~(\ref{eq:n2}), we obtain
\begin{equation}
\mathcal V_{\rm TF}\cdot\mu_2
=
\int_{\mathcal V_{\rm TF}} \dd^3r\,\mathcal D[n_1]
-\frac12\oint_{\partial\mathcal V_{\rm TF}}
\frac{U_1^2}{|\nabla U_0|}\,\dd S.
\end{equation}

Consider a radial Thomas--Fermi distribution occupying
$a<r<b$, where $a=0$ corresponds to a filled condensate.
We evaluate the volume and surface contributions separately.

Using the convolution form of the dipolar interaction,
Eqs.~(\ref{eq:fidd}) and (\ref{eq:Ddef}), the order of
integration can be exchanged. This is equivalent to first
evaluating the dipolar field generated by a uniform distribution
occupying the Thomas--Fermi volume, represented by
$\Theta(U_0)$, and then integrating it against $n_1$:
\begin{equation}
\int_{\mathcal V_{\rm TF}}\dd^3r\,\mathcal D[n_1]
=
\int\dd^3r\,n_1(\rr)
\mathcal D[\Theta(U_0)](\rr).
\end{equation}

For a filled sphere, this uniform dipolar field vanishes
throughout its interior. For a shell, the occupied region
can be regarded as the difference between two uniformly
filled spheres, yielding
\begin{equation}
\mathcal D[\Theta(U_0)](r,\theta)
=
\frac{2ga^3}{r^3}P_2(\cos\theta),
\qquad a<r<b.
\end{equation}

Using $M_0'(r)=r^2n_0(r)$, we recognize that
\begin{equation}
\frac{1}{r}
\left[-n_0(r)+\frac{3M_0(r)}{r^3}\right]
=
-\frac{\dd}{\dd r}
\left(\frac{M_0(r)}{r^3}\right).
\end{equation}

Substituting the first-order density from
Eq.~(\ref{eq:n1}) and using the orthogonality of
Legendre polynomials, the volume integral becomes
\begin{equation}
\begin{aligned}
\int_{\mathcal V_{\rm TF}}\dd^3r\,\mathcal D[n_1]
&=\frac{16\pi ga^3}{5}
\int_a^b\frac{\dd r}{r}
\left[-n_0(r)+\frac{3M_0(r)}{r^3}\right]\\
&=-\frac{16\pi ga^3}{5}
\left[\frac{M_0(r)}{r^3}\right]_a^b\\
&=-\frac{4gN}{5}\left(\frac ab\right)^3.
\end{aligned}
\end{equation}

Here, $M_0(a)=0$, since the enclosed mass vanishes at
the inner boundary, whereas $M_0(b)=N/(4\pi)$ accounts
for the entire condensate. The volume contribution thus
vanishes for filled clouds and becomes negative when
a cavity is present.

We now turn to the surface contribution. From the general
first-order field, Eq.~(\ref{eq:U1_general}), we have
$U_1(a,\theta)=0$, since both $n_0(a)$ and $M_0(a)$
vanish. At the outer boundary, $n_0(b)=0$, while
$M_0(b)=N/(4\pi)$, giving
\begin{equation}
U_1(b,\theta)
=
\frac{3gN}{2\pi b^3}P_2(\cos\theta).
\end{equation}

Therefore, only the outer surface contributes.
Since the trapping potential is radial,
$|\nabla U_0|=|V'(b)|$ is constant over this surface
and can be taken outside the angular integral.
Using $\dd S=b^2\dd\Omega$ and
$\int\dd\Omega\,P_2^2=4\pi/5$, we obtain
\begin{equation}
\begin{aligned}
\oint_{\partial\mathcal V_{\rm TF}}
\frac{U_1^2}{|\nabla U_0|}\,\dd S
&=\frac{b^2}{|V'(b)|}
\left(\frac{3gN}{2\pi b^3}\right)^2
\int\dd\Omega\,P_2^2\\
&=\frac{9g^2N^2}{5\pi b^4|V'(b)|}.
\end{aligned}
\end{equation}

Combining both contributions, the second-order
chemical potential becomes
\begin{equation}
\mu_2=
-\frac{1}{\mathcal V_{\rm TF}}
\left[
\frac{4gN}{5}\left(\frac ab\right)^3
+\frac{9g^2N^2}{10\pi b^4|V'(b)|}
\right]<0.
\end{equation}

For a filled condensate, $a=0$ and $b=R$,
this simplifies to
\begin{equation}
\mu_2=-\frac{6g^2\bar n_0^2}{5R|V'(R)|},
\end{equation}
where $\bar n_0=N/\mathcal V_{\rm TF}$ is the mean
density of the non-dipolar condensate.

\begin{figure}[t]
    \centering
    \includegraphics[width=\columnwidth]{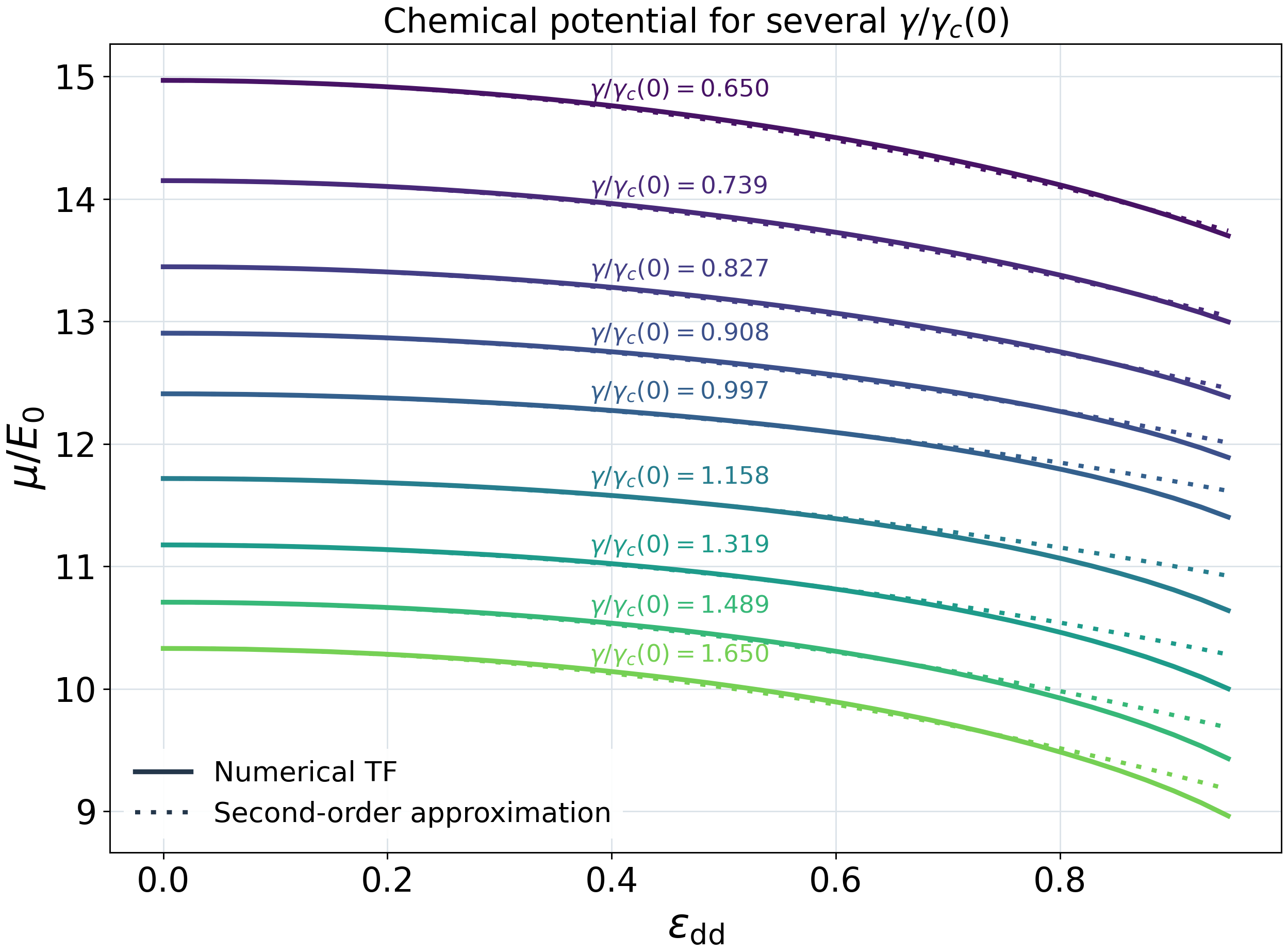}
    \caption{Chemical potential in units of $E_0=\hbar^2/(mL_0^2)$,
    where $m$ is the mass of a $^{164}\mathrm{Dy}$ atom and
    $L_0=1\,\mu\mathrm{m}$. For every $\gamma/\gamma_c(0)$ shown,
    $\mu$ decreases with increasing $\epsilon_{\mathrm{dd}}$.
    The second-order approximation (dotted) agrees closely with the
    numerical Thomas-Fermi results (solid).}
    \label{fig:chemical_potential_orders}
\end{figure}

The leading dipolar correction is therefore strictly negative.
Figure~\ref{fig:chemical_potential_orders} shows that, for the
quartic trap considered here, the numerical chemical potential
decreases with increasing $\edd$ across all
configurations. Remarkably, the second-order approximation
reproduces the numerical results with excellent accuracy over
a broad range of dipolar strengths. These results will be
central to our discussion of the dipolar enhancement of the
topological transition in the following section.

\subsection{Perturbative shift of the topological transition}
\label{dipolar_enhance}

We now use the perturbative Thomas--Fermi expansion to determine
the leading shift of the filled-to-shell topological transition.
The transition occurs when the Thomas--Fermi field vanishes at
the origin, $U(0)=0$. For a filled non-dipolar condensate,
including the critical point, we have $\mu_0-V(0)=gn_0(0)$.
Since $\mu_1=0$ for a radial trap and
$\mathcal D[n_0](0)=0$ by spherical symmetry, the transition
condition, expanded to second order in $\edd$, reads
\begin{equation}
0=U(0)=gn_0(0)+\edd^2[\mu_2-\mathcal D[n_1](0)].
\end{equation}

The leading correction to the chemical potential, $\mu_2<0$,
has already been determined in Appendix~\ref{chemical_potential}.
We therefore only need to evaluate $\mathcal D[n_1](0)$.

For a filled condensate of radius $R$, we use the convolution
form of the dipolar interaction, Eqs.~(\ref{eq:fidd}) and
(\ref{eq:Ddef}). At the origin, the dipolar kernel becomes
proportional to $P_2(\cos\theta)/r^3$, so that the factor
$r^{-3}$ combines with the spherical volume element
$r^2\dd r\,\dd\Omega$, leaving
\begin{equation}
\mathcal D[n_1](0)
=-\frac{3g}{2\pi}\int_0^R\frac{\dd r}{r}
\int\dd\Omega\,P_2(\cos\theta)n_1(r,\theta).
\end{equation}

Substituting the first-order density from
Eqs.~(\ref{eq:n1}) and (\ref{eq:U1_general}), and using
$\int\dd\Omega\,P_2^2=4\pi/5$, we obtain
\begin{equation}
\mathcal D[n_1](0)
=-\frac{12g}{5}\int_0^R\frac{\dd r}{r}
\left[-n_0(r)+\frac{3M_0(r)}{r^3}\right].
\end{equation}

The radial integrand is precisely the one encountered in the
previous subsection, where we established that it equals
$-\dd(M_0/r^3)/\dd r$. The integral therefore reduces
to a boundary term,
\begin{equation}
\mathcal D[n_1](0)
=\frac{12g}{5}\left[\frac{M_0(r)}{r^3}\right]_0^R
=\frac{4g}{5}[\bar n_0-n_0(0)].
\end{equation}

Here, we used $M_0(R)=N/(4\pi)$ and, by L'Hôpital's rule,
$M_0(r)/r^3\to n_0(0)/3$ as $r\to0$, with
$\bar n_0=N/\mathcal V_{\rm TF}$ denoting the mean density
of the non-dipolar condensate.

This result shows that the dipolar contribution at the center
can be attractive when $n_0(0)>\bar n_0$, as typically occurs
in centrally peaked condensates, or repulsive when
$n_0(0)<\bar n_0$. In particular, at the non-dipolar
critical point, $n_0(0)=0$, making this contribution
strictly repulsive.

Combining this result with the previously derived expression
for $\mu_2$, we obtain the general second-order transition
condition
\begin{equation}
gn_0(0)-\frac{4g\edd^2}{5}
\left[\bar n_0-n_0(0)
+\frac{3g\bar n_0^2}{2R|V'(R)|}\right]=0.
\label{eq:general_dipolar_transition}
\end{equation}

This result applies to any radial trapping potential
with a filled non-dipolar reference state and a regular
outer boundary. Both dipolar contributions favor central
depletion: the direct dipolar field is repulsive near the
transition, while the correction to the chemical potential
is strictly negative. Consequently, dipolar interactions
favor an earlier onset of the density void formation.

For the quartic trap, we can derive a particularly simple
analytical prediction for the transition shift by exploiting
the relative importance of the two second-order contributions.
Near the transition, the non-dipolar central density is small
compared with the mean density, so that
$\bar n_0-n_0(0)\simeq\bar n_0$.
With this approximation, the ratio between the
chemical-potential correction and the direct dipolar
contribution becomes
\begin{equation}
\frac{|\mu_2|}{\mathcal D[n_1](0)}
\simeq\frac{3g\bar n_0}{2R|V'(R)|}.
\end{equation}

For the quartic potential, the normalization condition
and the outer-boundary slope give
\begin{equation}
\bar n_0=\frac{4AR^2}{35g}(5R^2-7\gamma),
\quad
R|V'(R)|=4AR^2(R^2-\gamma).
\end{equation}
Substituting these expressions into the ratio yields
\begin{equation}
\frac{|\mu_2|}{\mathcal D[n_1](0)}
\simeq\frac{3}{70}
\frac{5R^2-7\gamma}{R^2-\gamma}.
\end{equation}

Since we are considering the regime near the transition,
it is reasonable to evaluate this expression at the
non-dipolar critical point, where $R_c^2=2\gamma_c(0)$.

\begin{equation}
\left.\frac{|\mu_2|}{\mathcal D[n_1](0)}\right|_c
=\frac{9}{70}\simeq0.13.
\end{equation}

The fraction arising from the direct
dipolar field is therefore
\begin{equation}
\frac{\mathcal D[n_1](0)}
{\mathcal D[n_1](0)+|\mu_2|}
=\frac{1}{1+9/70}
=\frac{70}{79}\simeq0.89.
\end{equation}
Thus, the direct dipolar field accounts for nearly
0.9 of the second-order correction, while the
remaining 0.1 comes from the reduction of the
chemical potential.

Neglecting this subdominant contribution, and once again
using the proximity to the non-dipolar transition to
approximate $\bar n_0\simeq\bar n_{0,c}$,
Eq.~(\ref{eq:general_dipolar_transition}) reduces to
\begin{equation}
\frac{n_0(0)}{\bar n_0}
\simeq\frac{n_0(0)}{\bar n_{0,c}}
\simeq\frac{4}{5}\edd^2.
\label{eq:simplified_dipolar_transition}
\end{equation}
Here, $n_0(0)$ is the non-dipolar central density
evaluated at the shifted transition,
$\gamma=\gamma_c(\edd)$, whereas $\bar n_{0,c}$
is the mean density at $\gamma_c(0)$.

For the quartic trap, the expansion of the non-dipolar
central density around $\gamma_c(0)$, derived in
Appendix~\ref{app:nondipolar}, gives
\begin{equation}
gn_0(0)\simeq
\frac{12A}{5}\gamma_c(0)
[\gamma_c(0)-\gamma].
\end{equation}
Combining this expansion with the simplified transition
condition and the critical mean density yields
\begin{equation}
\begin{aligned}
\frac{12A}{5}\gamma_c(0)
[\gamma_c(0)-\gamma_c(\edd)]
&\simeq\frac{4g}{5}\bar n_{0,c}\edd^2\\
&=\frac{96A}{175}\gamma_c^2(0)\edd^2.
\end{aligned}
\end{equation}
We finally obtain the simple prediction
\begin{equation}
\frac{\gamma_c(\edd)}{\gamma_c(0)}
\simeq1-\frac{8}{35}\edd^2.
\label{eq:gamma_critical_simplified2}
\end{equation}

This parameter-free prediction is independent of the
particle number, contact interaction strength, and
confinement scale. It captures the dominant physical
mechanism behind the transition shift and provides
a simple analytical benchmark for the numerical results.

\subsection{Perturbative Thomas--Fermi boundaries}\label{boundary}

In the main text, we introduced the perturbative expansion of the
Thomas--Fermi boundary around its non-dipolar position,
Eqs.~(\ref{eq:boundary_condition})--(\ref{eq:R_expansion}).
We now show how the boundary corrections follow from the corresponding
expansion of the Thomas--Fermi field.

Substituting Eqs.~(\ref{eq:U_expansion}) and
(\ref{eq:R_expansion}) into the boundary condition
$U(R(\theta),\theta)=0$, we expand each field in a Taylor series
around the unperturbed radius $R_0$, where $U_0(R_0)=0$.

As in the expansion of the Thomas--Fermi field in
Appendix~\ref{density}, we separate the boundary radius into
its non-dipolar value and a perturbative correction,
\begin{equation}
R(\theta)=R_0+\Delta R(\theta),
\qquad
\Delta R=\sum_{k=1}^{\infty}\edd^k R_k(\theta).
\end{equation}

The boundary condition can then be written as
\begin{equation}
U(R_0+\Delta R,\theta)=0.
\end{equation}
Substituting the perturbative expansion of $U$ and Taylor
expanding each $U_k$ around $R_0$, with $U_0(R_0)=0$,
we obtain
\begin{equation}
\begin{aligned}
0={}&\edd\left(U_0'R_1+U_1\right)+\\
&\edd^2\left(
U_0'R_2+\frac12 U_0''R_1^2
+U_1'R_1+U_2
\right)
+\mathcal O(\edd^3).
\end{aligned}
\end{equation}
Here, all fields and their radial derivatives are
evaluated at $r=R_0$.

Collecting equal powers of $\edd$ gives
\begin{equation}
R_1(\theta)
=
-\frac{U_1(R_0,\theta)}{U_0'(R_0)},
\label{eq:R1_general}
\end{equation}
and
\begin{equation}
R_2(\theta)
=
-\left.
\frac{
U_2+R_1\partial_rU_1+\frac{1}{2}R_1^2U_0''
}{U_0'}
\right|_{r=R_0}.
\label{eq:R2_general}
\end{equation}
This expansion requires a preexisting non-dipolar boundary
with $U_0'(R_0)\neq0$. In particular, the inner-boundary
expansion applies only to condensates that are already
hollow in the non-dipolar limit.

Consider such a condensate, occupying $a<r<b$.
At the outer boundary, Eq.~(\ref{eq:U1_general})
gives $U_1(b,\theta)\propto P_2(\cos\theta)$,
producing a quadrupolar deformation at first order.

At the inner boundary, however, $n_0(a)=0$ and
$M_0(a)=0$. Equation~(\ref{eq:U1_general}) then gives
\begin{equation}
U_1(a,\theta)=0,
\label{eq:U1_inner_zero}
\end{equation}
and therefore
\begin{equation}
R_{\rm in}^{(1)}(\theta)=0.
\label{eq:Rminus1_zero}
\end{equation}

At second order, Eq.~(\ref{eq:R2_general}) simplifies to
\begin{equation}
R_{\rm in}^{(2)}(\theta)
=
-\frac{U_2(a,\theta)}{U_0'(a)},
\label{eq:Rminus2_simple}
\end{equation}
where
\begin{equation}
U_2=\mu_2+gn_1+3g\partial_z^2\phi_1.
\label{eq:U2_inner_explicit}
\end{equation}
Since $n_1$ is purely quadrupolar and vanishes at
$r=a$, only the electrostatic contribution can introduce
angular dependence at this order.

Inside the cavity, $\phi_1$ satisfies Laplace's
equation. As shown in Appendix~\ref{app:electrostatic},
regularity at the origin requires
\begin{equation}
\phi_1^{\rm cav}(r,\theta)
\propto r^2P_2(\cos\theta).
\label{eq:phi1_cavity}
\end{equation}
Since $\partial_z^2(r^2P_2)=2$, the resulting dipolar
field is spatially uniform. Thus, $U_2(a,\theta)$
is isotropic, and
\begin{equation}
R_{\rm in}^{(2)}(\theta)=\mathrm{constant}.
\label{eq:Rminus2_isotropic}
\end{equation}

At third order, using $R_{\rm in}^{(1)}=0$,
the boundary expansion gives
\begin{equation}
R_{\rm in}^{(3)}(\theta)
=
-\left.
\frac{
U_3+R_{\rm in}^{(2)}\partial_rU_1
}{U_0'}
\right|_{r=a}.
\label{eq:Rminus3_general}
\end{equation}
Two contributions can now produce a quadrupolar
deformation. First, the $\ell=4$ component of the
second-order density generates a term proportional to
$r^4P_4$ in the cavity potential, whose second axial
derivative is proportional to $r^2P_2$. Second, the
isotropic displacement $R_{\rm in}^{(2)}$ introduces
the quadrupolar contribution
$R_{\rm in}^{(2)}\partial_rU_1$.

The inner surface can therefore develop its first
anisotropic deformation at third order, while the
outer surface responds already at first order.
This establishes the hierarchy summarized in
Eq.~(\ref{eq:leading_surfs}), independently of
the specific radial trapping potential.

\bibliographystyle{apsrev4-2}
\bibliography{dipolar-shell-references}

@PREAMBLE{
 "\providecommand{\noopsort}[1]{}" 
 # "\providecommand{\singleletter}[1]{#1}%" 
}

@book{PethickSmith2008,
  author    = {Pethick, C. J. and Smith, H.},
  title     = {Bose--Einstein Condensation in Dilute Gases},
  edition   = {2},
  publisher = {Cambridge University Press},
  year      = {2008}
}

@article{PhysRevA.103.053306,
  title = {Superfluid vortex dynamics on a spherical film},
  author = {Bereta, S{\'a}lvio J. and Caracanhas, M{\^o}nica A. and Fetter, Alexander L.},
  journal = {Phys. Rev. A},
  volume = {103},
  issue = {5},
  pages = {053306},
  numpages = {9},
  year = {2021},
  month = {May},
  publisher = {American Physical Society},
  doi = {10.1103/PhysRevA.103.053306},
  url = {https://link.aps.org/doi/10.1103/PhysRevA.103.053306}
}

@article{PhysRevA.75.013611,
  title = {Dynamics of condensate shells: Collective modes and expansion},
  author = {Lannert, C. and Wei, T.-C. and Vishveshwara, S.},
  journal = {Phys. Rev. A},
  volume = {75},
  issue = {1},
  pages = {013611},
  numpages = {4},
  year = {2007},
  month = {Jan},
  publisher = {American Physical Society},
  doi = {10.1103/PhysRevA.75.013611},
  url = {https://link.aps.org/doi/10.1103/PhysRevA.75.013611}
}

@article{PhysRevA.98.013609,
  title = {Static and dynamic properties of shell-shaped condensates},
  author = {Sun, Kuei and Padavi{\ifmmode \acute{c}\else \'{c}\fi{}}, Karmela and Yang, Frances and Vishveshwara, Smitha and Lannert, Courtney},
  journal = {Phys. Rev. A},
  volume = {98},
  issue = {1},
  pages = {013609},
  numpages = {24},
  year = {2018},
  month = {Jul},
  publisher = {American Physical Society},
  doi = {10.1103/PhysRevA.98.013609},
  url = {https://link.aps.org/doi/10.1103/PhysRevA.98.013609}
}

@article{Padavic_2017,
doi = {10.1209/0295-5075/120/20004},
url = {https://doi.org/10.1209/0295-5075/120/20004},
year = {2018},
month = {jan},
publisher = {EDP Sciences, IOP Publishing and Società Italiana di Fisica},
volume = {120},
number = {2},
pages = {20004},
author = {Padavić, Karmela and Sun, Kuei and Lannert, Courtney and Vishveshwara, Smitha},
title = {Physics of hollow Bose-Einstein condensates},
journal = {Europhysics Letters}
}

@article{PhysRevA.105.033324,
  title = {BCS-BEC crossover of atomic Fermi superfluid in a spherical bubble trap},
  author = {He, Yan and Guo, Hao and Chien, Chih-Chun},
  journal = {Phys. Rev. A},
  volume = {105},
  issue = {3},
  pages = {033324},
  numpages = {9},
  year = {2022},
  month = {Mar},
  publisher = {American Physical Society},
  doi = {10.1103/PhysRevA.105.033324},
  url = {https://link.aps.org/doi/10.1103/PhysRevA.105.033324}
}

@article{PhysRevResearch.4.013122,
  title = {Topological superfluid transition in bubble-trapped condensates},
  author = {Tononi, Andrea and Pelster, Axel and Salasnich, Luca},
  journal = {Phys. Rev. Res.},
  volume = {4},
  issue = {1},
  pages = {013122},
  numpages = {8},
  year = {2022},
  month = {Feb},
  publisher = {American Physical Society},
  doi = {10.1103/PhysRevResearch.4.013122},
  url = {https://link.aps.org/doi/10.1103/PhysRevResearch.4.013122}
}

@article{PhysRevA.102.043305,
  title = {Vortex-antivortex physics in shell-shaped Bose-Einstein condensates},
  author = {Padavi{\ifmmode \acute{c}\else \'{c}\fi{}}, Karmela and Sun, Kuei and Lannert, Courtney and Vishveshwara, Smitha},
  journal = {Phys. Rev. A},
  volume = {102},
  issue = {4},
  pages = {043305},
  numpages = {9},
  year = {2020},
  month = {Oct},
  publisher = {American Physical Society},
  doi = {10.1103/PhysRevA.102.043305},
  url = {https://link.aps.org/doi/10.1103/PhysRevA.102.043305}
}

@article{TONONI20241,
title = {Shell-shaped atomic gases},
journal = {Physics Reports},
volume = {1072},
pages = {1-48},
year = {2024},
note = {Shell-shaped atomic gases},
issn = {0370-1573},
doi = {https://doi.org/10.1016/j.physrep.2024.04.004},
url = {https://www.sciencedirect.com/science/article/pii/S0370157324001376},
author = {Andrea Tononi and Luca Salasnich}
}

@article{Bloch2008,
	author = {Bloch, I. and Dalibard, J. and Zwerger, W.},
	journal = {Reviews of Modern Physics},
	pages = {885},
	title = {Many-body physics with ultracold gases},
	volume = {80},
	year = {2008}}

@article{Eberlein2005,
  author = {C. Eberlein and S. Giovanazzi and D. H. J. O'Dell},
  title = {{Exact solution of the Thomas--Fermi equation for a trapped Bose--Einstein condensate with dipole--dipole interactions}},
  journal = {Phys. Rev. A},
  volume = {71},
  pages = {033618},
  year = {2005}
}

@article{Frahm1983,
  author = {C. P. Frahm},
  title = {{Some novel delta-function identities}},
  journal = {Am. J. Phys.},
  volume = {51},
  pages = {826--829},
  year = {1983}
}

@article{PhysRevLett.86.1195,
  title = {Two-Dimensional Atom Trapping in Field-Induced Adiabatic Potentials},
  author = {Zobay, O. and Garraway, B. M.},
  journal = {Phys. Rev. Lett.},
  volume = {86},
  issue = {7},
  pages = {1195--1198},
  numpages = {0},
  year = {2001},
  month = {Feb},
  publisher = {American Physical Society},
  doi = {10.1103/PhysRevLett.86.1195},
  url = {https://link.aps.org/doi/10.1103/PhysRevLett.86.1195}
}

@article{ISI:000440416700001,
	article-number = {{031002}},
	author = {Chang, D. E. and Douglas, J. S. and Gonzalez-Tudela, A. and Hung, C. -L. and Kimble, H. J.},
	doi = {{10.1103/RevModPhys.90.031002}},
	eissn = {{1539-0756}},
	issn = {{0034-6861}},
	journal = {{Reviews of Modern Physics}},
	month = {{AUG 1}},
	number = {{3}},
	orcid-numbers = {{Gonzalez-Tudela, Alejandro/0000-0003-2307-6967}},
	researcherid-numbers = {{Gonzalez-Tudela, Alejandro/A-2311-2011}},
	title = {{Colloquium: Quantum matter built from nanoscopic lattices of atoms and photons}},
	unique-id = {{ISI:000440416700001}},
	volume = {{90}},
	year = {{2018}}
    }

@article{PhysRevLett.88.170406,
	author = {G\'oral, K. and Santos, L. and Lewenstein, M.},
	doi = {10.1103/PhysRevLett.88.170406},
	issue = {17},
	journal = {Phys. Rev. Lett.},
	month = {Apr},
	numpages = {4},
	pages = {170406},
	publisher = {American Physical Society},
	title = {Quantum Phases of Dipolar Bosons in Optical Lattices},
	url = {http://link.aps.org/doi/10.1103/PhysRevLett.88.170406},
	volume = {88},
	year = {2002}}

@article{Gross995,
	author = {Gross, Christian and Bloch, Immanuel},
	doi = {10.1126/science.aal3837},
	issn = {0036-8075},
	journal = {Science},
	number = {6355},
	pages = {995--1001},
	publisher = {American Association for the Advancement of Science},
	title = {Quantum simulations with ultracold atoms in optical lattices},
	url = {https://science.sciencemag.org/content/357/6355/995},
	volume = {357},
	year = {2017}}

@article{PhysRevLett.84.2551,
	author = {Petrov, D. S. and Holzmann, M. and Shlyapnikov, G. V.},
	doi = {10.1103/PhysRevLett.84.2551},
	issue = {12},
	journal = {Phys. Rev. Lett.},
	month = {Mar},
	numpages = {0},
	pages = {2551--2555},
	publisher = {American Physical Society},
	title = {Bose-Einstein Condensation in Quasi-2D Trapped Gases},
	url = {https://link.aps.org/doi/10.1103/PhysRevLett.84.2551},
	volume = {84},
	year = {2000}}

@article{PhysRevLett.85.3745,
	author = {Petrov, D. S. and Shlyapnikov, G. V. and Walraven, J. T. M.},
	doi = {10.1103/PhysRevLett.85.3745},
	issue = {18},
	journal = {Phys. Rev. Lett.},
	month = {Oct},
	numpages = {0},
	pages = {3745--3749},
	publisher = {American Physical Society},
	title = {Regimes of Quantum Degeneracy in Trapped 1D Gases},
	url = {https://link.aps.org/doi/10.1103/PhysRevLett.85.3745},
	volume = {85},
	year = {2000}}

@article{PhysRevA.66.013615,
	author = {Al Khawaja, U. and Andersen, J. O. and Proukakis, N. P. and Stoof, H. T. C},
	doi = {10.1103/PhysRevA.66.013615},
	issue = {1},
	journal = {Phys. Rev. A},
	month = {Jul},
	numpages = {15},
	pages = {013615},
	publisher = {American Physical Society},
	title = {Low dimensional Bose gases},
	url = {https://link.aps.org/doi/10.1103/PhysRevA.66.013615},
	volume = {66},
	year = {2002}}

@article{ISI:000228752700007,
	article-number = {{041604}},
	author = {Meyrath, TP and Schreck, F and Hanssen, JL and Chuu, CS and Raizen, MG},
	doi = {{10.1103/PhysRevA.71.041604}},
	issn = {{1050-2947}},
	journal = {{Physical Review A}},
	month = {{APR}},
	number = {{4}},
	orcid-numbers = {{Schreck, Florian/0000-0001-8225-8803}},
	researcherid-numbers = {{Schreck, Florian/C-9206-2009}},
	times-cited = {{175}},
	title = {{Bose-Einstein condensate in a box}},
	unique-id = {{ISI:000228752700007}},
	volume = {{71}},
	year = {{2005}}}

@article{PhysRevA.69.023605,
	author = {Zobay, O. and Garraway, B. M.},
	doi = {10.1103/PhysRevA.69.023605},
	issue = {2},
	journal = {Phys. Rev. A},
	month = {Feb},
	numpages = {15},
	pages = {023605},
	publisher = {American Physical Society},
	title = {Atom trapping and two-dimensional Bose-Einstein condensates in field-induced adiabatic potentials},
	url = {https://link.aps.org/doi/10.1103/PhysRevA.69.023605},
	volume = {69},
	year = {2004}}

@article{garraway_2016_dsar9-b4f29,
	author = {Garraway, Barry M and Perrin, H{\'e}l{\`e}ne},
	doi = {10.1088/0953-4075/49/17/172001},
	journal = {Journal of Physics. B, Atomic, Molecular and Optical Physics},
	month = sep,
	number = 17,
	title = {Recent developments in trapping and manipulation of atoms with adiabatic potentials},
	url = {https://doi.org/10.1088/0953-4075/49/17/172001},
	volume = 49,
	year = 2016}

@article{Guo_2022,
	author = {Guo, Yanliang and Mercado Gutierrez, Emmanuel and Rey, David and Badr, Thomas and Perrin, Aur{\'e}lien and Longchambon, Laurent and Bagnato, Vanderlei Salvador and Perrin, H{\'e}l{\`e}ne and Dubessy, Romain},
	doi = {10.1088/1367-2630/ac919f},
	journal = {New Journal of Physics},
	month = {oct},
	number = {9},
	pages = {093040},
	publisher = {IOP Publishing},
	title = {Expansion of a quantum gas in a shell trap},
	url = {https://doi.org/10.1088/1367-2630/ac919f},
	volume = {24},
	year = {2022}}

@article{10.1063/5.0123440,
	author = {Rey, David and Thomas, Simon and Sharma, Rishabh and Badr, Thomas and Longchambon, Laurent and Dubessy, Romain and Perrin, H{\'e}l{\`e}ne},
	doi = {10.1063/5.0123440},
	issn = {0021-8979},
	journal = {Journal of Applied Physics},
	month = {12},
	number = {21},
	pages = {214401},
	title = {Loading a quantum gas from a hybrid dimple trap to a shell trap},
	url = {https://doi.org/10.1063/5.0123440},
	volume = {132},
	year = {2022}}

@article{10.1116/5.0242948,
	author = {Dubessy, Romain and Perrin, H{\'e}l{\`e}ne},
	doi = {10.1116/5.0242948},
	issn = {2639-0213},
	journal = {AVS Quantum Science},
	month = {01},
	number = {1},
	pages = {010501},
	title = {Quantum gases in bubble traps},
	url = {https://doi.org/10.1116/5.0242948},
	volume = {7},
	year = {2025}}

@article{PhysRevLett.133.143401,
	author = {Sharma, Rishabh and Rey, David and Longchambon, Laurent and Perrin, Aur{\'e}lien and Perrin, H{\'e}l{\`e}ne and Dubessy, Romain},
	doi = {10.1103/PhysRevLett.133.143401},
	issue = {14},
	journal = {Phys. Rev. Lett.},
	month = {Sep},
	numpages = {6},
	pages = {143401},
	publisher = {American Physical Society},
	title = {Thermal Melting of a Vortex Lattice in a Quasi-Two-Dimensional Bose Gas},
	url = {https://link.aps.org/doi/10.1103/PhysRevLett.133.143401},
	volume = {133},
	year = {2024}}

@article{2022Natur.606..281C,
	author = {Carollo, R. A. and Aveline, D. C. and Rhyno, B. and Vishveshwara, S. and Lannert, C. and Murphree, J. D. and Elliott, E. R. and Williams, J. R. and Thompson, R. J. and Lundblad, N.},
	date = {2022/06/01},
	doi = {10.1038/s41586-022-04639-8},
	id = {Carollo2022},
	isbn = {1476-4687},
	journal = {Nature},
	number = {7913},
	pages = {281--286},
	title = {Observation of ultracold atomic bubbles in orbital microgravity},
	url = {https://doi.org/10.1038/s41586-022-04639-8},
	volume = {606},
	year = {2022}}

@article{lundblad2019shell,
	author = {Lundblad, N. and Carollo, R. A. and Lannert, C. and Gold, M. J. and Jiang, X. and Paseltiner, D. and Sergay, N. and Aveline, D. C.},
	date = {2019/12/04},
	doi = {10.1038/s41526-019-0087-y},
	id = {Lundblad2019},
	isbn = {2373-8065},
	journal = {npj Microgravity},
	number = {1},
	pages = {30},
	title = {Shell potentials for microgravity Bose--Einstein condensates},
	url = {https://doi.org/10.1038/s41526-019-0087-y},
	volume = {5},
	year = {2019}}

@article{PhysRevA.106.013309,
  title = {Shell-shaped Bose-Einstein condensates based on dual-species mixtures},
  author = {Wolf, A. and Boegel, P. and Meister, M. and Bala{\ifmmode \check{z}\else \v{z}\fi{}}, A. and Gaaloul, N. and Efremov, M. A.},
  journal = {Phys. Rev. A},
  volume = {106},
  issue = {1},
  pages = {013309},
  numpages = {10},
  year = {2022},
  month = {Jul},
  publisher = {American Physical Society},
  doi = {10.1103/PhysRevA.106.013309},
  url = {https://link.aps.org/doi/10.1103/PhysRevA.106.013309}
}

@article{Merloti_2013,
	author = {Merloti, K and Dubessy, R and Longchambon, L and Perrin, A and Pottie, P-E and Lorent, V and Perrin, H},
	doi = {10.1088/1367-2630/15/3/033007},
	journal = {New Journal of Physics},
	month = {mar},
	number = {3},
	pages = {033007},
	publisher = {IOP Publishing},
	title = {A two-dimensional quantum gas in a magnetic trap},
	url = {https://doi.org/10.1088/1367-2630/15/3/033007},
	volume = {15},
	year = {2013}}

@article{Diniz:2020aa,
	author = {Diniz, Pedro C. and Oliveira, Eduardo A. B. and Lima, Aristeu R. P. and Henn, Emanuel A. L.},
	da = {2020/03/16},
	doi = {10.1038/s41598-020-61657-0},
	id = {Diniz2020},
	isbn = {2045-2322},
	journal = {Scientific Reports},
	number = {1},
	pages = {4831},
	title = {Ground state and collective excitations of a dipolar Bose-Einstein condensate in a bubble trap},
	ty = {JOUR},
	url = {https://doi.org/10.1038/s41598-020-61657-0},
	volume = {10},
	year = {2020}}

@article{PhysRevA.85.053631,
	author = {Adhikari, S. K.},
	doi = {10.1103/PhysRevA.85.053631},
	issue = {5},
	journal = {Phys. Rev. A},
	month = {May},
	numpages = {7},
	pages = {053631},
	publisher = {American Physical Society},
	title = {Dipolar Bose-Einstein condensate in a ring or in a shell},
	url = {https://link.aps.org/doi/10.1103/PhysRevA.85.053631},
	volume = {85},
	year = {2012}}

@article{PhysRevLett.132.026001,
	author = {Ciardi, Matteo and Cinti, Fabio and Pellicane, Giuseppe and Prestipino, Santi},
	doi = {10.1103/PhysRevLett.132.026001},
	issue = {2},
	journal = {Phys. Rev. Lett.},
	month = {Jan},
	numpages = {8},
	pages = {026001},
	publisher = {American Physical Society},
	title = {Supersolid Phases of Bosonic Particles in a Bubble Trap},
	url = {https://link.aps.org/doi/10.1103/PhysRevLett.132.026001},
	volume = {132},
	year = {2024}}

@article{ringsolids,
	author = {S\'anchez-Baena, J. and Bomb\'{\i}n, R. and Boronat, J.},
	doi = {10.1103/PhysRevResearch.6.033116},
	issue = {3},
	journal = {Phys. Rev. Res.},
	month = {Jul},
	numpages = {11},
	pages = {033116},
	publisher = {American Physical Society},
	title = {Ring solids and supersolids in spherical shell-shaped dipolar Bose-Einstein condensates},
	url = {https://link.aps.org/doi/10.1103/PhysRevResearch.6.033116},
	volume = {6},
	year = {2024}}

@article{PhysRevLett.95.150406,
	author = {Stuhler, J. and Griesmaier, A. and Koch, T. and Fattori, M. and Pfau, T. and Giovanazzi, S. and Pedri, P. and Santos, L.},
	issue = {15},
	journal = {Phys. Rev. Lett.},
	numpages = {4},
	pages = {150406},
	publisher = {American Physical Society},
	title = {Observation of Dipole--Dipole Interaction in a Degenerate Quantum Gas},
	volume = {95},
	year = {2005}}

@article{PhysRevLett.99.010403,
  title = {$^{39}\mathrm{K}$ Bose-Einstein Condensate with Tunable Interactions},
  author = {Roati, G. and Zaccanti, M. and D'Errico, C. and Catani, J. and Modugno, M. and Simoni, A. and Inguscio, M. and Modugno, G.},
  journal = {Phys. Rev. Lett.},
  volume = {99},
  issue = {1},
  pages = {010403},
  numpages = {4},
  year = {2007},
  month = {Jul},
  publisher = {American Physical Society},
  doi = {10.1103/PhysRevLett.99.010403},
  url = {https://link.aps.org/doi/10.1103/PhysRevLett.99.010403}
}

@article{PhysRevA.103.063301,
	author = {Lee, Au-Chen and Baillie, D. and Blakie, P. B. and Bisset, R. N.},
	doi = {10.1103/PhysRevA.103.063301},
	issue = {6},
	journal = {Phys. Rev. A},
	month = {Jun},
	numpages = {10},
	pages = {063301},
	publisher = {American Physical Society},
	title = {Miscibility and stability of dipolar bosonic mixtures},
	url = {https://link.aps.org/doi/10.1103/PhysRevA.103.063301},
	volume = {103},
	year = {2021}}

@article{Kumar_2017,
	author = {Kumar, Ramavarmaraja Kishor and Muruganandam, Paulsamy and Tomio, Lauro and Gammal, Arnaldo},
	doi = {10.1088/2399-6528/aa8db5},
	journal = {Journal of Physics Communications},
	month = {nov},
	number = {3},
	pages = {035012},
	publisher = {IOP Publishing},
	title = {Miscibility in coupled dipolar and non-dipolar Bose--Einstein condensates},
	url = {https://doi.org/10.1088/2399-6528/aa8db5},
	volume = {1},
	year = {2017}}

@article{Papp2008,
  title = {Tunable Miscibility in a Dual-Species Bose-Einstein Condensate},
  author = {Papp, S. B. and Pino, J. M. and Wieman, C. E.},
  journal = {Phys. Rev. Lett.},
  volume = {101},
  issue = {4},
  pages = {040402},
  numpages = {4},
  year = {2008},
  month = {Jul},
  publisher = {American Physical Society},
  doi = {10.1103/PhysRevLett.101.040402},
  url = {https://link.aps.org/doi/10.1103/PhysRevLett.101.040402}
}

@article{PhysRevA.84.041604,
  title = {Quantum fluctuations in dipolar Bose gases},
  author = {Lima, Aristeu R. P. and Pelster, Axel},
  journal = {Phys. Rev. A},
  volume = {84},
  issue = {4},
  pages = {041604(R)},
  numpages = {4},
  year = {2011},
  month = {Oct},
  publisher = {American Physical Society},
  doi = {10.1103/PhysRevA.84.041604},
  url = {https://link.aps.org/doi/10.1103/PhysRevA.84.041604}
}

@article{PhysRevA.86.063609,
  title = {Beyond mean-field low-lying excitations of dipolar Bose gases},
  author = {Lima, A. R. P. and Pelster, A.},
  journal = {Phys. Rev. A},
  volume = {86},
  issue = {6},
  pages = {063609},
  numpages = {16},
  year = {2012},
  month = {Dec},
  publisher = {American Physical Society},
  doi = {10.1103/PhysRevA.86.063609},
  url = {https://link.aps.org/doi/10.1103/PhysRevA.86.063609}
}

@Article{Bigagli2024,
author={Bigagli, Niccol{\`o}
and Yuan, Weijun
and Zhang, Siwei
and Bulatovic, Boris
and Karman, Tijs
and Stevenson, Ian
and Will, Sebastian},
title={Observation of Bose--Einstein condensation of dipolar molecules},
journal={Nature},
year={2024},
month={Jul},
day={01},
volume={631},
number={8020},
pages={289-293},
issn={1476-4687},
doi={10.1038/s41586-024-07492-z},
url={https://doi.org/10.1038/s41586-024-07492-z}
}

@Article{Zhang2026,
author={Zhang, Siwei
and Yuan, Weijun
and Bigagli, Niccol{\`o}
and Kwak, Haneul
and Karman, Tijs
and Stevenson, Ian
and Will, Sebastian},
title={Observation of self-bound droplets of ultracold dipolar molecules},
journal={Nature},
year={2026},
month={Mar},
day={01},
volume={651},
number={8106},
pages={601-606},
issn={1476-4687},
doi={10.1038/s41586-026-10245-9},
url={https://doi.org/10.1038/s41586-026-10245-9}
}

@article{Arazo_2021,
	author = {Arazo, Maria and Mayol, Ricardo and Guilleumas, Montserrat},
	doi = {10.1088/1367-2630/ac37c9},
	journal = {New Journal of Physics},
	month = {nov},
	number = {11},
	pages = {113040},
	publisher = {IOP Publishing},
	title = {Shell-shaped condensates with gravitational sag: contact and dipolar interactions},
	url = {https://doi.org/10.1088/1367-2630/ac37c9},
	volume = {23},
	year = {2021}}

@dataset{de_castro_diniz_2026_25308303,
  author       = {de Castro Diniz, Pedro},
  title        = {Numerical data for "Hollowing transition in shell-
                   trapped dipolar Bose–Einstein condensates"
                  },
  month        = dec,
  year         = 2026,
  publisher    = {Zenodo},
  doi          = {10.5281/zenodo.25308303},
  url          = {https://doi.org/10.5281/zenodo.25308303},
}

\end{document}